\documentclass[11pt,a4paper]{article}

\usepackage[T1]{fontenc}
\usepackage[english]{babel}
\usepackage{lmodern}
\usepackage{microtype}
\usepackage[normalem]{ulem}
\usepackage{verbatim}

\usepackage{amsmath,amssymb,mathtools,bm,mathrsfs}
\usepackage{amsthm}

\newtheorem{proposition}{Proposition}
\numberwithin{equation}{section}
\allowdisplaybreaks[2]

\usepackage{geometry}
\usepackage{graphicx}
\usepackage{booktabs}
\usepackage{tikz}
\usepackage{caption}
\usepackage{subcaption}
\usepackage{titlesec}
\titleformat{\section}{\large\bfseries}{\thesection}{0.85em}{}
\titleformat{\subsection}{\normalsize\bfseries}{\thesubsection}{0.8em}{}
\titleformat{\subsubsection}{\normalsize\itshape}{\thesubsubsection}{0.8em}{}
\titlespacing*{\section}{0pt}{3.0ex plus 1ex minus .2ex}{1.35ex}
\titlespacing*{\subsection}{0pt}{2.4ex plus .8ex minus .2ex}{1.05ex}

\usepackage{tocloft}
\usepackage{xcolor}
\definecolor{colorx}{HTML}{7101df}
\usepackage{cite}
\usepackage{hyperref}
\hypersetup{
  colorlinks=true,
  urlcolor=colorx,
  citecolor=blue,
  linkcolor=colorx,
  filecolor=blue,
  linktocpage=true,
  pdftitle={Ergoregion Mergers in a New Light: Five-Dimensional Myers--Perry Binaries},
  pdfauthor={Enrique Mier-Alonso, Mar\'ia J. Rodr\'iguez, Samuel Rosende Herrero}
}
\newcommand{\email}[1]{\href{mailto:#1}{\texttt{#1}}}

\begin{document}

\begin{titlepage}


\vspace*{-1cm}
\noindent{\small\textcolor{colorx}{IFT--UAM/CSIC-26-175}}

\vspace{2.0cm}


\begin{center}

{\fontsize{20}{24}\selectfont\bfseries
Ergoregion Mergers in a New Light\par}

\vspace{3mm}

{\fontsize{20}{24}\selectfont\bfseries
Five-Dimensional Myers--Perry Binaries\par}

\end{center}

\vspace{0.85cm}


\begin{center}

{\large\bfseries Enrique Mier-Alonso}%
\textsuperscript{1,2}%
\footnote{\email{enrique.mier@estudiante.uam.es}},
\quad
{\large\bfseries Mar\'ia J. Rodr\'iguez}%
\textsuperscript{2,3}%
\footnote{\email{majo.rodriguez.b@gmail.com}},
\quad
{\large\bfseries Samuel Rosende Herrero}%
\textsuperscript{1,2}%
\footnote{\email{samuel.rosende@uam.es}}

\vspace{0.8cm}

{\footnotesize

\textsuperscript{1}
Instituto de F\'isica Te\'orica, IFT-UAM/CSIC,
Cantoblanco, 28049 Madrid, Spain

\vspace{0.2cm}

\textsuperscript{2}
Departamento de F\'isica Te\'orica,
Universidad Aut\'onoma de Madrid,
Cantoblanco, 28049 Madrid, Spain

\vspace{0.2cm}

\textsuperscript{3}
Department of Physics, Utah State University,
4415 Old Main Hill Road, Logan, UT 84322, USA

}

\end{center}


\vspace{2.35cm}

\begin{abstract}
\normalsize

We present a complete analytical classification of ergoregion mergers in aligned binaries of extremal 5D Myers--Perry black holes within a recently constructed family of regular multicentered vacuum solutions. By recasting the ergosurface condition as a level-set problem, we uncover an exact criterion that determines the merger mechanism, governed by a single combination $\delta$ of the individual black-hole dipole parameters. For $\delta^2\leq1$, the ergoregions merge directly on the symmetry axis, whereas for $\delta^2>1$, they first merge along an off-axis critical circle, giving rise to a bounded non-ergoregion cavity that eventually vanishes through a subsequent axial transition. We determine the corresponding critical separations and characterize the resulting changes in the global topology of the spatial ergosurfaces. Finally, we prove that every regular bounded cavity admits a static timelike geodesic at a unique position on its internal symmetry axis and supports null Killing geodesics both on and away from it. The axial null orbit is unique, spatially closed along the compact $\psi$-fiber, and unstable under axial perturbations, whereas off-axis null Killing geodesics necessarily involve both rotational directions.

\end{abstract}

\end{titlepage}

\tableofcontents

\newpage

\section{Introduction}
\label{sec:introduction}

Higher-dimensional black holes (BHs) provide a rich setting in which to explore the interplay between rotation, horizon topology, and the geometry of stationary spacetimes. This diversity is already evident in five dimensions, where rotation can occur in two independent planes. The Myers--Perry family, which generalizes the Kerr solution to higher dimensions, provides a natural example of rotating vacuum BHs with spherical horizons, possessing topology $S^3$ in five dimensions~\cite{Myers:1986un}. However, unlike in four dimensions, vacuum BHs need not have spherical horizons. The discovery of asymptotically flat black rings, whose horizons have topology $S^1\times S^2$, demonstrated that distinct solutions can share the same mass and angular momenta, thereby establishing the nonuniqueness of stationary vacuum BHs in five dimensions~\cite{Emparan:2001wn}. More elaborate configurations, such as black Saturns, further enrich this diversity by allowing multiple disconnected horizons within a single stationary spacetime~\cite{Elvang:2007rd}.\smallskip

Despite this diversity, constructing regular configurations of multiple BHs with spherical horizons has proved challenging in vacuum gravity~\cite{Emparan:2008eg}. Earlier asymptotically flat, static five-dimensional multi-BH solutions required conical singularities to counterbalance the gravitational attraction between their constituents~\cite{Tan:2003jz}. Indeed, an earlier double Myers--Perry solution retained such singularities, associated with force imbalance, and could also exhibit torsion ones associated with torque imbalance~\cite{Herdeiro:2008en}. Regular vacuum binaries have nevertheless been constructed with Kaluza--Klein asymptotics, where an intermediate bubble can support static or rotating BHs in equilibrium~\cite{Elvang:2002br,Tomizawa:2007mz}.\smallskip

Recently, Tomizawa, Sakamoto, and Suzuki constructed a family of stationary, extremal multicentered Myers--Perry solutions of five-dimensional vacuum gravity~\cite{Tomizawa:2026soz}. Their construction relies on expressing the underlying geometry in terms of two harmonic functions on a flat three-dimensional base. By extending these functions to multiple sources, configurations with arbitrarily positioned BH centers can be obtained. For dimensionless dipole parameters satisfying $|j_i|<1/2$, each center corresponds to a smooth Killing horizon with spatial topology $S^3$, and the geometry is free of curvature singularities and closed timelike curves on and outside the horizons. In the aligned binary configuration, the two horizons are separated by an intermediate bubble region, and the axis between them is free of conical singularities. The solutions are asymptotically locally Minkowskian, with asymptotically locally Euclidean spatial sections. For two centers, the spatial cross-section at infinity has the lens-space topology $L(2,1)=S^3/\mathbb{Z}_2$.\smallskip

An important feature of rotating BHs is the presence of an ergoregion, where the stationary Killing vector $\partial_t$, timelike at spatial infinity, becomes spacelike. With the mostly-plus signature, this region is characterized by $g_{tt}>0$, while its boundary, the ergosurface, is defined by $g_{tt}=0$. From a physical perspective, the existence of such regions allows for the possibility of negative Killing-energy states, which underlie mechanisms of rotational energy extraction, such as the Penrose process~\cite{Penrose:1969pc}, and superradiance~\cite{Brito:2015oca}. From a geometrical perspective, configurations containing multiple BHs exhibit a richer structure, as their ergosurfaces may approach one another and eventually merge, undergoing changes in connectivity and topology independently of the event horizons.\smallskip

Understanding where and how such mergers occur, and the geometrical structures they may produce, is therefore of particular interest. This problem was investigated by Elvang et al.~\cite{Elvang:2008qi} in several higher-dimensional vacuum configurations, including black Saturns and an earlier double Myers--Perry solution. Their analysis revealed universal merger angles for singly spinning configurations, while showing that this universality generally breaks down when rotation occurs in multiple planes. Related studies of doubly spinning black rings further uncovered ergosurface self-mergers accompanied by changes in topology~\cite{Durkee:2008an,Cortier:2010cc}. Moreover, enclosed non-ergoregion domains have been identified in rotating Kaluza--Klein multi-BH solutions of five-dimensional Einstein--Maxwell--Chern--Simons theory~\cite{Matsuno:2008fn} and, more recently, in capped BHs of five-dimensional minimal supergravity~\cite{Suzuki:2024phv}. These findings motivate a systematic investigation of the regular aligned binary of Ref.~\cite{Tomizawa:2026soz}: how do the individual dipole parameters determine whether the ergosurfaces first meet on the symmetry axis or away from it? Under what conditions can their merger enclose a bounded non-ergoregion cavity, and what consequences might such a region have for geodesic motion?\smallskip

In this work, we address these questions by providing a complete analytical classification of ergoregion mergers in the regular aligned binary and, to the best of our knowledge, the first dedicated analytical investigation of geodesic motion within the bounded non-ergoregion cavity that may form as a result.\smallskip

For the former, by reformulating the ergosurface condition as a level-set problem, we show that a single combination of the individual dipole parameters determines the merger mechanism. We obtain the corresponding critical separations and merger angles, and classify the resulting changes in the topology of the spatial ergosurfaces.\smallskip

For the latter, we prove that every regular bounded cavity admits, on its internal symmetry axis, a static timelike geodesic at a unique axial position and a spatially closed null geodesic along the compact $\psi$-fiber. The null orbit is unique among null Killing geodesics involving a single rotational direction throughout the cavity and is unstable under null perturbations along the symmetry axis. Moreover, we establish that it is the common limit of two distinct local analytic families of off-axis null Killing geodesics involving both rotational directions.\smallskip

The paper is organized as follows. Section~\ref{sec:geometry} introduces the aligned binary geometry and the ergoregion condition. Section~\ref{sec:aligned_critical_points} classifies the critical points and determines the corresponding merger angles. Section~\ref{sec:global_topology} examines the merger sequences and the global topology of the spatial ergosurfaces. Section~\ref{sec:cavity_nature} investigates the geodesic properties of the non-ergoregion cavity. Finally, Section~\ref{sec:conclusions} presents our discussion and conclusions.

\section{Geometry and ergoregion condition}
\label{sec:geometry}

\subsection{The aligned two-center solution}
\label{subsec:aligned_geometry}

We consider the stationary, extremal multicentered Myers--Perry solutions of five-dimensional vacuum Einstein gravity constructed in Ref.~\cite{Tomizawa:2026soz}. The construction is based on the extremal branch $m=(a_1-a_2)^2$, with the parameter combinations $a_\pm=(a_1\pm a_2)/2$, where $a_1$ and $a_2$ are the rotation parameters associated with the two independent rotation planes of the original BH solution. In particular, we restrict ourselves to the aligned binary configuration, in which both BHs are located on the $z$ axis of the three-dimensional Euclidean base and their dipole contributions are oriented along this same axis.\smallskip

The solution is characterized by two harmonic functions, $f$ and $g$, corresponding to monopole and dipole contributions, respectively. Away from the BH centers, they satisfy $\Delta_3 f=\Delta_3 g=0$, where $\Delta_3$ is the flat-space Laplacian on the three-dimensional Euclidean base, and take the form
\begin{equation}
    f=\sum_{i=1}^{2}\frac{1}{R_i},\qquad
    g=\sum_{i=1}^{2}\frac{j_i(z-z_i)}{R_i^3},\qquad
    R_i=\sqrt{\rho^2+(z-z_i)^2}.
    \label{eq:aligned_harmonics_dimful}
\end{equation}
Here $z_i$ denotes the position of the $i$-th BH center, whereas $j_i$ parametrizes its signed dipole contribution along the $z$ axis. Throughout this work, we impose $a_->0$ and $|j_i|<1/2$, for which the solution has regular Killing horizons whose spatial cross-sections have nonzero area and topology $S^3$~\cite{Tomizawa:2026soz}. Without loss of generality, we place the two centers symmetrically about the origin, $z_{1,2}=\mp d_0/2$, where $d_0>0$ is their coordinate separation in the three-dimensional Euclidean base.\smallskip

In order to simplify the subsequent calculations, we introduce dimensionless coordinates and functions according to
\begin{equation}
    \widehat\rho=\frac{\rho}{a_-^2},\quad
    \widehat z=\frac{z}{a_-^2},\quad
    r_i=\frac{R_i}{a_-^2},\quad
    d=\frac{d_0}{a_-^2},\quad
    u=a_-^2f,\quad v=a_-^4g,
    \label{eq:aligned_rescalings_space}
\end{equation}
together with $\widehat t=t/a_-$ and $d\widehat s^2=ds^2/a_-^2$. We henceforth omit the hats on the dimensionless quantities.\smallskip

With these definitions, the BH centers are located at $z_{1,2}=\mp d/2$, and the harmonic functions become
\begin{equation}
    u=\sum_{i=1}^{2}\frac{1}{r_i},\qquad
    v=\sum_{i=1}^{2}\frac{j_i(z-z_i)}{r_i^3},\qquad
    r_i=\sqrt{\rho^2+(z-z_i)^2}.
    \label{eq:aligned_harmonics_dimless}
\end{equation}
We work in coordinates $(t,\psi,\rho,\phi,z)$ where $(\rho,\phi,z)$ are cylindrical coordinates on the three-dimensional Euclidean base and $\psi$ is the angular coordinate associated with the Killing vector $\partial_\psi$. With the mostly-plus metric signature, the dimensionless line element can be written as
\begin{align}
    ds^2={}&\frac{\mathcal H_-}{\mathcal H_+}
    \left[
        d\psi-\frac{u^2-2v}{2\mathcal H_-}
        (dt+\omega^0_\phi\,d\phi)
        +\omega^1_\phi\,d\phi
    \right]^2
    -\frac{(dt+\omega^0_\phi\,d\phi)^2}{\mathcal H_-}+\mathcal H_+
    \left(d\rho^2+dz^2+\rho^2d\phi^2\right),
    \label{eq:aligned_metric_dimless}
\end{align}
where the metric functions are
\begin{align}
    \mathcal H_-&=\frac12(u^2-2v+2u+2),\hspace{10mm}
    \mathcal H_+=\frac12(u^2+2v+2u),
    \label{eq:aligned_H_dimless}\\[2mm]
    \omega^0_\phi&=\rho^2\sum_{i=1}^{2}\frac{j_i}{r_i^3},\hspace{30.8mm}
    \omega^1_\phi=-\sum_{i=1}^{2}\frac{z-z_i}{r_i}
    +\omega^0_\phi.
    \label{eq:aligned_omega_dimless}
\end{align}
With the angular identifications $\psi\sim\psi+4\pi$
and $\phi\sim\phi+2\pi$ of Ref.~\cite{Tomizawa:2026soz}, the aligned binary is free of conical singularities between the two BHs. Moreover, the constant-time spatial sections are asymptotically locally Euclidean, with spatial infinity having the topology $L(2,1)=S^3/\mathbb{Z}_2$.

\subsection{Ergoregion condition and critical separations}
\label{subsec:aligned_ergoregion}

For a stationary spacetime, the ergoregion is defined as the region where the stationary Killing vector $k=\partial_t$, normalized to have unit timelike norm at spatial infinity, becomes spacelike. With the mostly-plus signature adopted above, this corresponds to $g_{tt}>0$, whereas its boundary, the ergosurface, is determined by $g_{tt}=0$.\smallskip

From the dimensionless line element in Eq.~(\ref{eq:aligned_metric_dimless}), the coefficient of $dt^2$ is given by
\begin{equation}
    g_{tt}=\frac{\mathcal H_-}{\mathcal H_+}\left(\frac{u^2-2v}{2\mathcal H_-}\right)^2-\frac{1}{\mathcal H_-}.
    \label{eq:aligned_gtt_intermediate}
\end{equation}
Substituting $\mathcal H_\pm$ yields
\begin{equation}
    g_{tt}=\frac{u^2-2u-2v}{u^2+2u+2v}.
    \label{eq:aligned_gtt}
\end{equation}
The denominator is strictly positive in the regular exterior. Indeed, $|j_i|<1/2$ implies
\begin{equation}
    |v|\leq\sum_{i=1}^{2}\frac{|j_i|}{r_i^2}<\frac{1}{2}\sum_{i=1}^{2}\frac{1}{r_i^2}<\frac{1}{2}\left(\sum_{i=1}^{2}\frac{1}{r_i}\right)^2=\frac{u^2}{2}.
    \label{eq:aligned_v_bound}
\end{equation}
As a consequence, $u^2+2v>0$. Defining 
\begin{equation}
    E(\rho,z)\equiv u^2-2u-2v,
    \label{eq:aligned_E_def}
\end{equation}
we can write the ergosurface and ergoregion conditions simply as $E=0$ and $E>0$, respectively.\smallskip

Since $E$ depends on $d$ through the separation of the centers, it is convenient to introduce a second rescaling of the cylindrical coordinates
\begin{equation}
    \xi=\frac{\rho}{d},\qquad
    \zeta=\frac{z}{d},\qquad
    \zeta_1=-\frac12,\quad \zeta_2=\frac12,
    \label{eq:aligned_fixedcentre_coords}
\end{equation}
and the distances
\begin{equation}
    \sigma_i=\sqrt{\xi^2+(\zeta-\zeta_i)^2}.
    \label{eq:aligned_sigmas}
\end{equation}
The centers now remain fixed at $\zeta=\pm 1/2$, while the harmonic functions scale as
\begin{align}
    u&=\frac{U}{d},\hspace{10mm}U(\xi,\zeta)=\sum_{i=1}^{2}\frac{1}{\sigma_i},
    \label{eq:aligned_U_def}\\
    v&=\frac{V}{d^2},\hspace{9.3mm}V(\xi,\zeta)=\sum_{i=1}^{2}\frac{j_i(\zeta-\zeta_i)}{\sigma_i^3}.
    \label{eq:aligned_V_def}
\end{align} 
Substituting these expressions into Eq.~(\ref{eq:aligned_E_def}), we find
\begin{equation}
    E=\frac{1}{d^2}\left(U^2-2d\,U-2V\right).
    \label{eq:aligned_E_scaling}
\end{equation}
We can conveniently rewrite Eq.~(\ref{eq:aligned_E_scaling}) by introducing a suitable function $K$, defined as
\begin{equation}
    K(\xi,\zeta)=\frac{U}{2}-\frac{V}{U}.
    \label{eq:aligned_K_def}
\end{equation}
With this definition, Eq.~(\ref{eq:aligned_E_scaling}) takes the form
\begin{equation}
    E=\frac{2U}{d^2}(K-d).
    \label{eq:aligned_EK}
\end{equation}
Since $U>0$ away from the centers, the ergosurface and the ergoregion conditions become
\begin{equation}
    K=d\quad\text{(ergosurface)},\qquad
    K>d\quad\text{(ergoregion)}.
    \label{eq:aligned_level_sets}
\end{equation}
For fixed $(j_1,j_2)$, the function $K(\xi,\zeta)$ does not depend explicitly on the black-hole separation. Therefore, instead of solving a different ergosurface equation for each value of $d$, we can study the level sets of $K$, with the separation playing the role of the level.\smallskip

The behaviour of $K$ near the black-hole centers and at spatial infinity will also be relevant. Applying the bound in Eq.~(\ref{eq:aligned_v_bound}) to $U$ and $V$, we obtain $U^2>2|V|$, which guarantees that $K>0$ everywhere away from the centers. Moreover, near the $i$-th center,
\begin{equation}
    K=\frac{\frac12-j_i\cos\theta_i}{\sigma_i}+O(1),
    \label{eq:aligned_K_near_centre}
\end{equation}
where $\theta_i$ is the polar angle measured from the positive $z$ direction. Since $|j_i|<1/2$, $K$ diverges positively at both centers, whereas $K\to0$ at spatial infinity. Consequently, for any $0<d_1<d_2<\infty$, the band $K^{-1}([d_1,d_2])$ is compact in the three-dimensional Euclidean base punctured at the two BH centers. If this band contains no critical points, the normalized gradient flow identifies its level sets diffeomorphically~\cite[Theorem~3.1]{Milnor1963}. Therefore, the topology of the level sets can only change at critical values of $K$, characterized by 
\begin{equation}
    K(\xi_{\rm c},\zeta_{\rm c})=d_{\rm c},\qquad
    \partial_\xi K(\xi_{\rm c},\zeta_{\rm c})=0,\qquad
    \partial_\zeta K(\xi_{\rm c},\zeta_{\rm c})=0.
    \label{eq:aligned_critical_levels}
\end{equation}
Here and below, spatial derivatives are taken with respect to the fixed-center coordinates $(\xi,\zeta,\phi)$, with $d$ held fixed.

\section{Critical-point classification}
\label{sec:aligned_critical_points}

We now proceed to classify the stationary points of $K$, whose values determine the critical separations of the ergosurfaces.\smallskip

For the aligned binary, axial symmetry implies that the function $K$ is independent of the azimuthal coordinate $\phi$. Consequently, we can restrict the critical-point analysis to the meridional half-plane $(\xi,\zeta)$, with $\xi\geq0$, distinguishing between critical points on the symmetry axis ($\xi=0$) and those away from it ($\xi>0$), which correspond to critical circles in the three-dimensional Euclidean base.

\subsection{General properties of the critical points}
\label{subsec:aligned_critical_general}

To characterize the behaviour of a given stationary point, we shall examine the Hessian of $K$. Notice that, on the ergosurface and at a stationary point, Eq.~(\ref{eq:aligned_EK}) implies
\begin{equation}
    \left.\partial_a\partial_b E\right|_{\rm c}
    =\left.\frac{2U}{d_{\rm c}^{\,2}}\,
      \partial_a\partial_b K\right|_{\rm c}.
    \label{eq:aligned_hessian_equivalence}
\end{equation}
Since the prefactor is positive, both functions have the same Hessian signature at the critical point, provided the derivatives are taken in corresponding spatial coordinates.\smallskip

Furthermore, the harmonicity of $U$ and $V$ allows us to establish a restriction on the possible types of critical points. Indeed, applying the Euclidean Laplacian to Eq.~(\ref{eq:aligned_E_scaling}), we obtain
\begin{equation}
    \Delta_3 E=\frac{2}{d^2}|\nabla_3 U|^2\geq0,
    \label{eq:aligned_E_subharmonic}
\end{equation}
where $\nabla_3$ denotes the Euclidean gradient on the
three-dimensional base. Since $\partial_\xi U<0$ for $\xi>0$, the gradient of $U$ cannot vanish on any open subset of the regular exterior. Therefore, $E$ is subharmonic and nonconstant on every open subset, so the strong maximum principle excludes interior local maxima~\cite{GilbargTrudinger2001}. The same conclusion holds for $K$. Indeed, if $K$ had a local maximum at some point $p$, choosing $d=K(p)>0$ in Eq.~(\ref{eq:aligned_EK}) would imply $E(p)=0$ and $E\leq0$ in a neighbourhood of $p$, contradicting the maximum principle.

\subsection{On-axis critical points}
\label{subsec:aligned_interior_axis}

We first consider the axis segment between the two BHs, where $\xi=0$ and $-1/2<\zeta<1/2$. Introducing $\eta=2\zeta$, with $-1<\eta<1$, the distances from the centers reduce to
\begin{equation}
    \sigma_1=\frac{1+\eta}{2},\qquad
    \sigma_2=\frac{1-\eta}{2}.
    \label{eq:aligned_interior_axis_distances}
\end{equation}
Substituting these expressions into the definition of $K$, we obtain
\begin{equation}
    K_{\rm ax}(\eta)=\frac{1-2j_1}{1+\eta}+\frac{1+2j_2}{1-\eta}+j_1-j_2.
    \label{eq:aligned_axis_K}
\end{equation}
For simplicity, let us define
\begin{equation}
    \alpha=\sqrt{1-2j_1},\qquad
    \beta=\sqrt{1+2j_2}.
    \label{eq:aligned_alpha_beta}
\end{equation}
Differentiating Eq.~(\ref{eq:aligned_axis_K}) with respect to $\eta$ gives
\begin{equation}
    \frac{dK_{\rm ax}}{d\eta}=-\frac{\alpha^2}{(1+\eta)^2}+\frac{\beta^2}{(1-\eta)^2},\qquad
    \frac{d^2K_{\rm ax}}{d\eta^2}=\frac{2\alpha^2}{(1+\eta)^3}+\frac{2\beta^2}{(1-\eta)^3}>0.
    \label{eq:aligned_axis_derivatives}
\end{equation}
Thus, $K_{\rm ax}$ is strictly convex in the interval $-1<\eta<1$. Also, since its first derivative changes sign between the two endpoints, there is exactly one stationary point on the internal axis, given by
\begin{equation}
    \eta_{\rm ax}=\frac{\alpha-\beta}{\alpha+\beta},\qquad
    \zeta_{\rm ax}=\frac{\alpha-\beta}{2(\alpha+\beta)},
    \label{eq:aligned_axial_position}
\end{equation}
which determines the critical separation,
\begin{equation}
    d_{\rm ax}=K_{\rm ax}(\eta_{\rm ax})=1+\alpha\beta.
    \label{eq:aligned_dax}
\end{equation}
In the dimensionless coordinates of Sec.~\ref{subsec:aligned_geometry}, the corresponding axial position is $z_{\rm ax}=d_{\rm ax}\zeta_{\rm ax}$. In particular, when $j_1=-j_2$ we have $\alpha=\beta$, and the stationary point lies at the midpoint $\eta_{\rm ax}=0$.\smallskip

For the two exterior segments of the symmetry axis, corresponding to $\zeta>1/2$ and $\zeta<-1/2$, we introduce $s=2|\zeta|>1$, such that both regions can be described by
\begin{equation}
    K_\pm(s)=\frac{2s^2\mp(j_1+j_2)(s^2+1)-2(j_2-j_1)s}{s(s^2-1)},
    \label{eq:aligned_exterior_axis_K}
\end{equation}
where the upper and lower signs refer to the positive and negative exterior axis, respectively. Differentiating with respect to $s$, we obtain
\begin{equation}
    \frac{dK_\pm}{ds}=\frac{-2s^2(s^2+1)\pm(j_1+j_2)(s^4+4s^2-1)+4(j_2-j_1)s^3}{s^2(s^2-1)^2}.
    \label{eq:aligned_exterior_axis_derivative}
\end{equation}
To determine the sign, we conveniently define
\begin{equation}
    Q_0=2s^2(s^2+1)>0,\qquad
    Q_1=s^4+4s^2-1>0,\qquad
    Q_2=4s^3>0,
\end{equation}
for $s>1$, satisfying
\begin{equation}
    Q_0-Q_1=(s^2-1)^2>0,\qquad
    Q_0-Q_2=2s^2(s-1)^2>0.
\end{equation}
Therefore, the numerator of Eq.~(\ref{eq:aligned_exterior_axis_derivative}) is bounded from above by
\begin{equation}
    -Q_0+|j_1+j_2|Q_1+|j_2-j_1|Q_2\leq\bigl(|j_1+j_2|+|j_2-j_1|-1\bigr)Q_0<0,
\end{equation}
where we have used the condition $|j_1+j_2|+|j_2-j_1|<1$, equivalent to $|j_i|<1/2$. Consequently, $K_\pm$ is strictly decreasing with $s$ on both exterior segments, excluding additional stationary points on the symmetry axis.

\subsubsection{Hessian and local classification}
\label{subsubsec:aligned_axis_hessian}

Once the critical point has been identified, we proceed to determine its local behaviour by examining the Hessian of $K$. Since the azimuthal coordinate $\phi$ is undefined on the symmetry axis, we evaluate the Hessian in regular Cartesian coordinates, which, due to axial symmetry, becomes diagonal. Direct differentiation at the stationary point yields
\begin{equation}
    \left.K_{\zeta\zeta}\right|_{\rm ax}=\frac{(\alpha+\beta)^4}{\alpha\beta}>0,
    \qquad
    \left.K_{\xi\xi}\right|_{\rm ax}=\frac12\left.K_{\zeta\zeta}\right|_{\rm ax}
    (\delta^2-1),
    \label{eq:aligned_axial_hessian}
\end{equation}
where we have introduced the combination
\begin{equation}
    \delta=\frac{1}{\alpha}-\frac{1}{\beta}.
    \label{eq:aligned_delta_def}
\end{equation}
Since $\left.K_{\zeta\zeta}\right|_{\rm ax}>0$, the sign of $\left.K_{\xi\xi}\right|_{\rm ax}$ determines the nature of the critical point, leading to the following classification in terms of $\delta^2$:
\begin{equation}
    \begin{array}{ll}
      \delta^2<1: & \text{axial saddle point},\\[1mm]
      \delta^2>1: & \text{local minimum},\\[1mm]
      \delta^2=1: & \text{degenerate critical point}.
    \end{array}
    \label{eq:aligned_axis_classification}
\end{equation}
We defer the analysis of the degenerate case $\delta^2=1$ until Sec.~\ref{subsubsec:aligned_offaxis_degenerate}, after examining the off-axis critical points.

\subsection{Off-axis critical circles}
\label{subsec:aligned_off_axis}

We now investigate whether additional critical points exist away from the symmetry axis, corresponding to the region $\xi>0$ of the meridional half-plane. To simplify the subsequent analysis, it is convenient to introduce prolate spheroidal coordinates $(\lambda,\mu)$, adapted to the two-center configuration,
\begin{equation}
    \lambda=\sigma_1+\sigma_2,\qquad
    \mu=\sigma_1-\sigma_2,
    \label{eq:aligned_prolate_def}
\end{equation}
with inverse relations
\begin{equation}
    \xi=\frac12\sqrt{(\lambda^2-1)(1-\mu^2)},\qquad
    \zeta=\frac{\lambda\mu}{2}.
    \label{eq:aligned_prolate_inverse}
\end{equation}
The off-axis domain is $\lambda>1$ and $-1<\mu<1$, and the harmonic functions become
\begin{equation}
    U=\frac{4\lambda}{\lambda^2-\mu^2},\qquad V=4\left[\frac{j_1(\lambda\mu+1)}{(\lambda+\mu)^3}+\frac{j_2(\lambda\mu-1)}{(\lambda-\mu)^3}\right].
    \label{eq:aligned_UV_prolate}
\end{equation}
Consequently,
\begin{equation}
    K(\lambda,\mu)=\frac{2\lambda}{\lambda^2-\mu^2}-\frac{\lambda^2-\mu^2}{\lambda}\left[\frac{j_1(\lambda\mu+1)}{(\lambda+\mu)^3}+\frac{j_2(\lambda\mu-1)}{(\lambda-\mu)^3}\right].
    \label{eq:aligned_K_prolate}
\end{equation}
Since the coordinate transformation is regular away from the symmetry axis, the critical-point conditions established in Eq.~(\ref{eq:aligned_critical_levels}) can be equivalently imposed in the new coordinates. To simplify the resulting stationary equations, we introduce the linear combinations
\begin{equation}
    A=j_1+j_2,\qquad B=j_2-j_1.
    \label{eq:aligned_AB_def}
\end{equation}
The regularity conditions become $|A|+|B|<1$. Since $K$ is affine in these parameters, we can write
\begin{equation}
    K=K_0+A K_A+B K_B,
    \label{eq:aligned_K_AB}
\end{equation}
where
\begin{align}
    K_0&=\frac{2\lambda}{\lambda^2-\mu^2},\\[2mm]
    K_A&=-\frac{\mu(\lambda^4+3\lambda^2\mu^2-3\lambda^2-\mu^2)}{\lambda(\lambda^2-\mu^2)^2},\\[2mm]
    K_B&=-\frac{3\lambda^2\mu^2-\lambda^2+\mu^4-3\mu^2}{(\lambda^2-\mu^2)^2}.
    \label{eq:aligned_Kvariables}
\end{align}
The equations $K_\lambda=K_\mu=0$ can therefore be expressed as the linear system
\begin{equation}
    \begin{pmatrix}
      \partial_\lambda K_A&\partial_\lambda K_B\\
      \partial_\mu K_A&\partial_\mu K_B
    \end{pmatrix}
    \begin{pmatrix}A\\B\end{pmatrix}=-\begin{pmatrix}\partial_\lambda K_0\\
                      \partial_\mu K_0\end{pmatrix},
    \label{eq:aligned_offaxis_matrix}
\end{equation}
with the determinant of the coefficient matrix given by
\begin{equation}
    \det M=\det \begin{pmatrix}
        \partial_\lambda K_A &
        \partial_\lambda K_B\\
        \partial_\mu K_A &
        \partial_\mu K_B
    \end{pmatrix}
    =-\frac{2(\lambda^2-3)}{\lambda^2(\lambda^2-\mu^2)^2},
    \label{eq:aligned_offaxis_Mdet}
\end{equation}
which vanishes only at $\lambda=\sqrt{3}$ in the off-axis domain. For $\lambda\neq\sqrt{3}$, solving the system gives
\begin{align}
    A_{\rm c}&=\frac{2\lambda^2\mu\bigl(3\lambda^4+5\lambda^2\mu^2-3\lambda^2+3\mu^2\bigr)}{(\lambda^2-\mu^2)^2(\lambda^2-3)},
    \label{eq:aligned_Ac}\\[2mm]
    B_{\rm c}&=-\lambda\left[1+\frac{2\mu^2\bigl[\lambda^2(7\lambda^2-3)+(\lambda^2+3)\mu^2\bigr]}{(\lambda^2-\mu^2)^2(\lambda^2-3)}\right].
    \label{eq:aligned_Bc}
\end{align}
At an admissible stationary point $(\lambda_{\rm c},\mu_{\rm c})$, substitution into $K$ gives the critical separation
\begin{equation}
    d_{\rm off}=
    \frac{\lambda_{\rm c}\bigl[\lambda_{\rm c}^2
    -3\bigl((\lambda_{\rm c}^2+1)\mu_{\rm c}^2+1\bigr)\bigr]}
    {(\lambda_{\rm c}^2-\mu_{\rm c}^2)
    (\lambda_{\rm c}^2-3)},
    \label{eq:aligned_doff}
\end{equation}
where $A_{\rm c}(\lambda_{\rm c},\mu_{\rm c})=A$ and $B_{\rm c}(\lambda_{\rm c},\mu_{\rm c})=B$.\smallskip

However, not all solutions of the stationary-point equations are compatible with the regularity conditions. For $\lambda>\sqrt{3}$, Eq.~(\ref{eq:aligned_Bc}) gives $B_{\rm c}\leq-\lambda<-1$, violating $|B|<1$.

\noindent At $\lambda=\sqrt{3}$, the coefficient matrix $M$ becomes singular. For the linear system to admit a solution, its right-hand side must be compatible with the linearly dependent columns of $M$, requiring
\begin{equation}
    \det
    \begin{pmatrix}
        -\partial_\lambda K_0 &
        \partial_\lambda K_B\\
        -\partial_\mu K_0 &
        \partial_\mu K_B
    \end{pmatrix}\Bigg|_{\lambda=\sqrt{3}}
    =-\frac{72\mu(1+\mu^2)}{(3-\mu^2)^4}=0.
\end{equation}
Hence, $\mu=0$ in the off-axis domain. However, at $\mu=0$, the function $K$ reduces to
\begin{equation}
    K(\lambda,0)=\frac{2}{\lambda}+\frac{B}{\lambda^2},
    \label{eq:aligned_offaxis_K_equatorial}
\end{equation}
whose radial derivative satisfies
\begin{equation}
    \partial_\lambda K(\lambda,0)=-\frac{2}{\lambda^3}(\lambda+B)<0,
    \label{eq:equatorial_radial_derivative}
\end{equation}
since $|B|<1$. Consequently, every admissible off-axis critical circle must lie within
\begin{equation}
    1<\lambda<\sqrt{3},\qquad 0<|\mu|<1.
    \label{eq:aligned_offaxis_domain}
\end{equation}

\subsubsection{Hessian, existence and uniqueness}
\label{subsubsec:aligned_offaxis_uniqueness}

Having established the admissible region for off-axis critical points, we first determine their local behaviour. We denote by $H_K$ the Hessian of $K$ with respect to $(\lambda,\mu)$, obtained by differentiating at fixed $A$ and $B$ and then substituting $A=A_{\rm c}(\lambda,\mu)$ and $B=B_{\rm c}(\lambda,\mu)$. In the domain of Eq.~(\ref{eq:aligned_offaxis_domain}),
\begin{equation}
    \det H_K=-\frac{12\left[\mu^2\left(\lambda^4(47-5\lambda^2)+45\lambda^2+9\right)+\lambda^2(\lambda^2-1)(\lambda^2-3)^2\right]}{(\lambda^2-\mu^2)^4(\lambda^2-3)^2}<0.
    \label{eq:aligned_offaxis_hessian}
\end{equation}
Thus, any admissible off-axis stationary point is a nondegenerate saddle in the meridional plane and generates a critical circle in the Euclidean base.\smallskip

To establish existence and uniqueness, we study the equations $A_{\rm c}=A$ and $B_{\rm c}=B$. Beginning with the second condition, for fixed $\lambda$, direct differentiation gives
\begin{equation}
    \partial_\mu B_{\rm c}=\frac{4\lambda^3\mu\left[\lambda^2(7\lambda^2-3)+3\mu^2(3\lambda^2+1)\right]}{(\lambda^2-\mu^2)^3(3-\lambda^2)}.
    \label{eq:aligned_Bc_mu_derivative}
\end{equation}
In the admissible domain, we have $\operatorname{sgn}\left(\partial_\mu B_c\right)=\operatorname{sgn}(\mu)$. Since $B_{\rm c}$ is even under $\mu\to-\mu$, it is sufficient to consider $0<\mu<1$, where $B_{\rm c}$ is strictly increasing. Moreover,
\begin{equation}
    B_{\rm c}(\lambda,0)=-\lambda<-1,\qquad\lim_{\mu\to1^-}B_{\rm c}(\lambda,\mu)=\frac{\lambda(\lambda^6+9\lambda^4+3\lambda^2+3)}{(3-\lambda^2)(\lambda^2-1)^2}>1.
    \label{eq:aligned_Bc_endpoints}
\end{equation}
Consequently, for every fixed $B\in(-1,1)$ and $1<\lambda<\sqrt{3}$, the equation $B_{\rm c}=B$ has exactly one positive solution $\mu=\mu_B(\lambda)$ and one negative solution $\mu=-\mu_B(\lambda)$.

We next impose the condition $A_{\rm c}=A$. From Eq.~(\ref{eq:aligned_Ac}), we have $\operatorname{sgn}(A_{\rm c})=-\operatorname{sgn}(\mu)$ throughout the admissible domain, which excludes $A=0$ since $\mu\neq0$. Thus, for $A\neq0$, only the branch with $\mu$ of opposite sign to $A$ can satisfy this condition. To establish uniqueness along this branch, we examine the variation of $A_{\rm c}$ along $B_{\rm c}=B$. Implicit differentiation gives
\begin{equation}
    \left.\frac{dA_{\rm c}}{d\lambda}\right|_{B_{\rm c}=B}=\frac{1}{\partial_\mu B_{\rm c}}\det\frac{\partial(A_{\rm c},B_{\rm c})}{\partial(\lambda,\mu)}.
    \label{eq:aligned_offaxis_Ac_monotonic}
\end{equation}
To determine the sign of the Jacobian, we differentiate the stationary-point equations after substituting $A=A_{\rm c}(\lambda,\mu)$ and $B=B_{\rm c}(\lambda,\mu)$, obtaining
\begin{equation}
    H_K+M\,\frac{\partial(A_{\rm c},B_{\rm c})}{\partial(\lambda,\mu)}=0.
    \label{eq:aligned_offaxis_map_jacobian}
\end{equation}
Since $\det H_K<0$ and $\det M>0$ in the admissible region, we find
\begin{equation}
    \det\frac{\partial(A_{\rm c},B_{\rm c})}{\partial(\lambda,\mu)}=\frac{\det H_K}{\det M}<0.
    \label{eq:aligned_offaxis_jacobian_sign}
\end{equation}
Combining this result with $\operatorname{sgn}(\partial_\mu B_{\rm c})=\operatorname{sgn}(\mu)=-\operatorname{sgn}(A)$, we find $\operatorname{sgn}(dA_{\rm c}/d\lambda)=\operatorname{sgn}(A)$. Consequently, $|A_{\rm c}|$ increases strictly with $\lambda$ along the branch, implying that at most one off-axis critical circle can exist for fixed $A$ and $B$.\smallskip

Existence follows from the endpoint values of $|A_{\rm c}|$ along $B_{\rm c}=B$. As $\lambda\to1^+$, the positive branch $\mu_B(\lambda)$ approaches a value $\mu_0(B)>0$, determined by
\begin{equation}
    B=\frac{3\mu_0^4+6\mu_0^2-1}{(1-\mu_0^2)^2},
    \qquad
    \mu_0^2=\frac{\sqrt{3+2B}-1}{\sqrt{3+2B}+3}.
    \label{eq:aligned_offaxis_mu0_limit}
\end{equation}
Substituting into $A_{\rm c}$, we obtain
\begin{equation}
    \lim_{\lambda\to1^+}|A_{\rm c}|
    =\frac{8\mu_0^3}{(1-\mu_0^2)^2}
    =\sqrt{B^2-3+2\sqrt{3+2B}}
    \equiv A_0(B).
    \label{eq:aligned_offaxis_A0}
\end{equation}
At the other endpoint, $\lambda\to\sqrt{3}^-$, setting $\varepsilon=3-\lambda^2\to0^+$, the condition $B_{\rm c}=B$ yields
\begin{equation}
    \mu_B^2=\frac{\varepsilon}{12}\left(1+\frac{B}{\sqrt{3}}\right)+O(\varepsilon^2),\qquad|A_{\rm c}|\sim\frac{12|\mu_B|}{\varepsilon}\longrightarrow+\infty.
    \label{eq:aligned_offaxis_upper_limit}
\end{equation}
Therefore, $A_{\rm c}=A$ has exactly one off-axis solution when $|A|>A_0(B)$. At equality, the limiting solution lies on the symmetry axis.\smallskip

Finally, this condition can be expressed in terms of the parameter $\delta$. Using
\begin{equation}
    \alpha^2=1+B-A,\qquad\beta^2=1+B+A,
\end{equation}
we find
\begin{equation}
    \delta^2=\frac{2\left(1+B-\sqrt{(1+B)^2-A^2}\right)}{(1+B)^2-A^2}.
    \label{eq:aligned_offaxis_delta_AB}
\end{equation}
For fixed $B$, $\delta^2$ increases with $|A|$, and $\delta^2=1$ is equivalent to $|A|=A_0(B)$. Consequently, the number of admissible off-axis critical circles is
\begin{equation}
    N_{\rm off}=
    \begin{cases}
        0,&\delta^2\leq1,\\[1mm]
        1,&\delta^2>1.
    \end{cases}
    \label{eq:aligned_offaxis_count}
\end{equation}

\subsubsection{Degenerate critical point}
\label{subsubsec:aligned_offaxis_degenerate}

The boundary $\delta^2=1$ corresponds to the limit where the off-axis critical circle collapses onto the axial critical point. As shown in Eq.~(\ref{eq:aligned_axial_hessian}), the transverse Hessian eigenvalues vanish at this point, so higher-order terms are required to determine its local behaviour.\smallskip

In prolate coordinates, the critical point is located at $(\lambda,\mu)=(1,\eta_{\rm ax})$. To examine its local behaviour, we expand $K-d_{\rm ax}$ around this point. Introducing $\Delta\lambda=\lambda-1$ and $\Delta\mu=\mu-\eta_{\rm ax}$, the expansion at $\delta^2=1$ is
\begin{align}
    K-d_{\rm ax}\approx\frac{1}{(1-\eta_{\rm ax}^2)^3}
    \Big[&8\eta_{\rm ax}^2(\Delta\mu)^2+16\eta_{\rm ax}(1-2\eta_{\rm ax}^2)\Delta\lambda\Delta\mu
    \nonumber\\
    &+(23\eta_{\rm ax}^4-14\eta_{\rm ax}^2-1)
    (\Delta\lambda)^2
    \Big].
    \label{eq:aligned_degenerate_expansion_initial}
\end{align}
To eliminate the mixed term, we introduce the shifted coordinate
\begin{equation}
    X=(\mu-\eta_{\rm ax})+\frac{1-2\eta_{\rm ax}^2}{\eta_{\rm ax}}(\lambda-1),
    \label{eq:aligned_degenerate_shift}
\end{equation}
which is well defined since $\delta^2=1$ implies $\eta_{\rm ax}\neq0$. This allows the expansion to be rewritten as
\begin{equation}
    K-d_{\rm ax}
    =\frac{8\eta_{\rm ax}^2}
    {(1-\eta_{\rm ax}^2)^3}X^2
    -\frac{9}{1-\eta_{\rm ax}^2}
    (\lambda-1)^2+\cdots.
    \label{eq:aligned_degenerate_expansion}
\end{equation}
Near the symmetry axis, the coordinate transformation in Eq.~(\ref{eq:aligned_prolate_inverse}) gives
\begin{equation}
    \xi^2\simeq
    \frac{1-\eta_{\rm ax}^2}{2}(\lambda-1).
    \label{eq:aligned_degenerate_radial}
\end{equation}
Consequently, the leading local behaviour becomes
\begin{equation}
    K-d_{\rm ax}
    =\frac{8\eta_{\rm ax}^2}
    {(1-\eta_{\rm ax}^2)^3}X^2
    -\frac{36}{(1-\eta_{\rm ax}^2)^3}
    \xi^4+\cdots.
    \label{eq:aligned_degenerate_quartic}
\end{equation}
Therefore, since the two leading contributions have opposite signs, the degenerate critical point is a higher-order saddle, with the first nonzero transverse contribution appearing at quartic order. Consequently, the two meridional ergosurface branches meet tangentially at the critical point.

\subsection{Merger angles}
\label{subsec:aligned_merger_angles}

The local behaviour near the critical points also determines the opening angles of the ergosurface branches. Following the procedure of Ref.~\cite{Elvang:2008qi}, we obtain their tangent lines from the quadratic expansion of $K$ at each nondegenerate merger point. Throughout this subsection, the merger angle is defined as the opening angle of the non-ergoregion sector in the meridional plane. The induced meridional metric is $d^2\mathcal H_+(d\xi^2+d\zeta^2)$, with a positive conformal factor, so Euclidean angles in $(\xi,\zeta)$ coincide with physical meridional ones.

\subsubsection{Merger angle on the axis}
\label{subsubsec:aligned_merger_angle}

For $\delta^2<1$, the merger occurs at the on-axis critical point. The quadratic expansion around that point gives
\begin{equation}
    K-d_{\rm ax}\approx\frac12\left.K_{\zeta\zeta}\right|_{\rm ax}
      \left[(\zeta-\zeta_{\rm ax})^2-\frac{1-\delta^2}{2}\,\xi^2\right].
    \label{eq:aligned_axis_local_expansion}
\end{equation}
Setting $K=d_{\rm ax}$, the tangent lines to the two branches are given by
\begin{equation}
    \zeta-\zeta_{\rm ax}=\pm\sqrt{\frac{1-\delta^2}{2}}\,\xi.
    \label{eq:aligned_merger_tangents}
\end{equation}
The corresponding merger angle is
\begin{equation}
    \Theta_{\rm ax}(\delta)=2\arctan\sqrt{\frac{1-\delta^2}{2}},
      \qquad \delta^2<1,
    \label{eq:aligned_merger_angle}
\end{equation}
which approaches zero as $\delta^2\to 1^-$.\smallskip

In particular, for $j_1=-j_2$, we have $\delta=0$, and therefore
\begin{equation}
    \Theta_{\rm ax}(0)=2\arctan\frac{1}{\sqrt{2}}\simeq70.53^\circ,
    \label{eq:aligned_opposite_merger_angle}
\end{equation}
which also corresponds to the maximum value for any $j_1,j_2$.\smallskip

This result agrees with the axial merger angle obtained in Ref.~\cite{Elvang:2008qi} for their singly spinning double Myers--Perry Configuration A. Interestingly, although our solution belongs to a generally doubly spinning family, the condition $j_1=-j_2$ places the critical point at the midpoint between the two BHs, where $\nabla_3u=0$. Consequently, Eq.~(\ref{eq:aligned_E_subharmonic}) gives $\Delta_3E=0$ at the merger point, and axial symmetry fixes the Hessian ratio.

\subsubsection{Merger angle off the axis}
\label{subsubsec:offaxis_merger_angle}

For $\delta^2>1$, the merger occurs at the off-axis critical circle. However, since the prolate coordinates do not preserve angles, we express the meridional Hessian in $(\xi,\zeta)$ and diagonalize it at the critical point, denoting its eigenvalues by $h_\pm$, where $h_-<0<h_+$, and their corresponding orthogonal coordinates by $(s_-,s_+)$. The quadratic expansion gives
\begin{align}
    K-d_{\rm off}\approx&\frac{1}{2}\left(h_+s_+^2+h_- s_-^2\right).
    \label{eq:offaxis_expansion}
\end{align}
Setting $K=d_{\rm off}$, the tangent lines to the two branches are given by
\begin{equation}
    s_+=\pm\sqrt{-\frac{h_-}{h_+}}\,s_-.
    \label{eq:offaxis_merger_tangents}
\end{equation}
The corresponding merger angle is
\begin{equation}
    \Theta_{\rm off}=2\arctan\sqrt{-\frac{h_-}{h_+}}.
    \label{eq:offaxis_merger_angle}
\end{equation}
The subharmonicity of $E$ imposes a bound on this angle. Since $\partial_\xi E=0$ at the off-axis critical point, the cylindrical Laplacian reduces to the trace of the meridional Hessian. Using Eqs.~(\ref{eq:aligned_hessian_equivalence}--\ref{eq:aligned_E_subharmonic}), we obtain
\begin{equation}
    h_++h_-=\left.(K_{\xi\xi}+K_{\zeta\zeta})\right|_{\rm c}=\left.\frac{|\nabla_3 U|^2}{U}\right|_{\rm c}>0.
    \label{eq:aligned_offaxis_trace}
\end{equation}
The inequality is strict since $\partial_\xi U<0$ for $\xi>0$. Consequently, $-h_-<h_+$, which implies
\begin{equation}
    0<\Theta_{\rm off}<90^\circ.
    \label{eq:aligned_offaxis_angle_bound}
\end{equation}
However, this bound is not optimal. As demonstrated in Appendix~\ref{app:offaxis_angle_bound}, the supremum of the off-axis merger angle is $\Theta_{\rm sup}\approx67.591^\circ$, approached in the limit $j_1=j_2\to\pm1/2$.\smallskip

The parameter dependence of the off-axis merger angle is consistent with the analysis of Ref.~\cite{Elvang:2008qi}, where singly spinning Weyl configurations exhibit a universal right angle, whereas multiply spinning configurations generally display nonuniversal merger angles.

\section{Global ergoregion topology}
\label{sec:global_topology}

The critical-point classification obtained in the previous section allows us to determine how the ergoregions change as the separation between the two centers varies. For fixed $(j_1,j_2)$, the ergoregion in the three-dimensional base is defined by $K(\xi,\zeta)>d$, with $K=d$ being its boundary. Every connected component has a center in its closure, since otherwise $K$ would attain an interior maximum in a compact region free of centers, contrary to Sec.~\ref{subsec:aligned_critical_general}. For sufficiently large $d$, the ergoregion consists of two disconnected components, each surrounding one BH.

\subsection{Merger sequences}
\label{subsec:aligned_merger_sequences}

Combining the critical-point classification of the previous section with the global behaviour of $K$, we obtain the following classification of ergoregion mergers in the regular aligned binary.\smallskip

\begin{proposition}[Ergoregion merger classification]
\label{prop:merger_classification}
For fixed $|j_1|,|j_2|<1/2$, the merger sequence is completely determined by $\delta^2$:
\begin{enumerate}
    \item[(i)] For $\delta^2\leq1$, the two ergoregions merge directly on the symmetry axis at $d=d_{\rm ax}$, through a nondegenerate saddle for $\delta^2<1$ or a degenerate tangential contact for $\delta^2=1$.

    \item[(ii)] For $\delta^2>1$, the ergoregions first merge along a unique off-axis critical circle at $d=d_{\rm off}>d_{\rm ax}$. The merged ergoregion encloses a bounded non-ergoregion cavity for $d_{\rm ax}<d<d_{\rm off}$, which disappears at the subsequent axial transition.
\end{enumerate}
No additional merger transitions occur within the regular aligned family.
\end{proposition}

\begin{figure}[h!]
    \centering
    \includegraphics[width=0.9\linewidth]{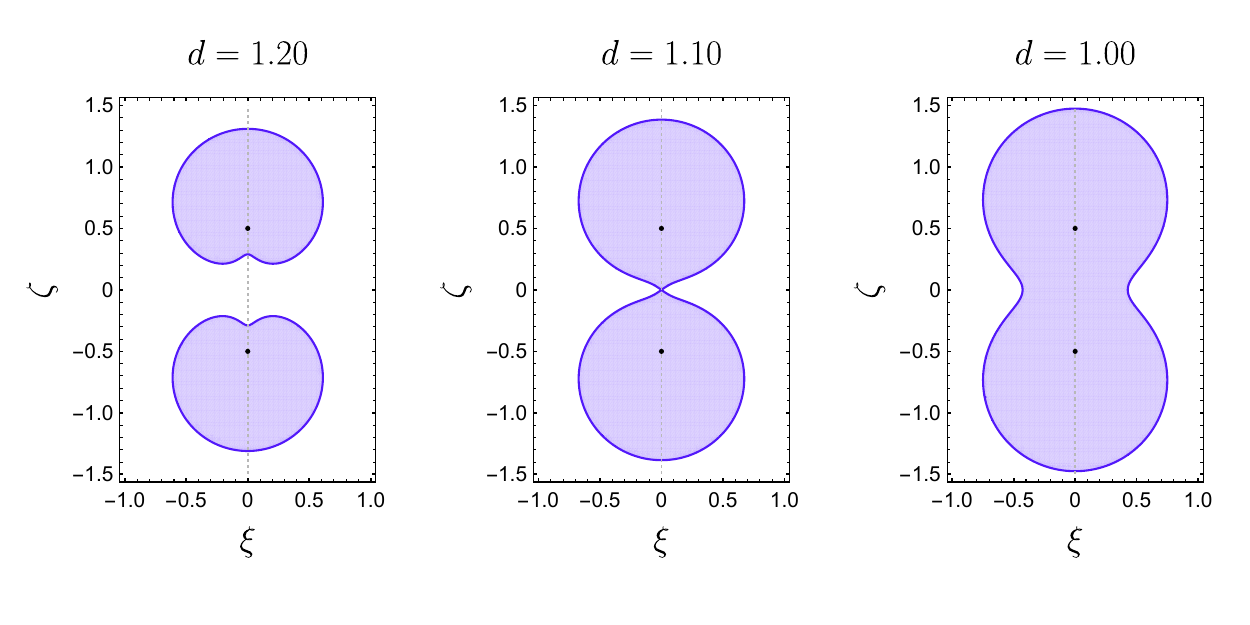}
    \caption{Evolution of the ergoregions for $j_1=-j_2=0.45$, with $\delta^2=0$ and $d_{\rm ax}=1.1$, in the $(\xi,\zeta)$ plane. From left to right: two disconnected ergoregions ($d=1.2>d_{\rm ax}$), axial saddle merger of the ergoregions ($d=d_{\rm ax}$), and a single connected ergoregion ($d_{\rm ax}>d=1$). The shaded regions represent the ergoregions, while the black dots indicate the BH centers. For visualization, the meridional half-plane is reflected across the symmetry axis.}
    \label{fig:aligned_direct_merger}
\end{figure}

For $\delta^2\leq1$, the axial critical point is the only stationary point of $K$. Together with its local classification in Sec.~\ref{sec:aligned_critical_points}, this establishes part (i) of Proposition~\ref{prop:merger_classification}. The corresponding sequence is illustrated in Fig.~\ref{fig:aligned_direct_merger} for $j_1=-j_2=0.45$, with $\delta^2=0$ and $d_{\rm ax}=1.1$.\smallskip

\newpage
For $\delta^2>1$, the existence of an axial minimum and a unique off-axis saddle circle does not by itself determine the ordering of their critical levels. To establish this, notice that $K>d_{\rm ax}$ along the internal axis except at its strict minimum. Since this critical point is a local minimum of $K$ in the meridional plane, a small off-axis detour allows us to construct a compact path connecting neighbourhoods of the two centers with $K>d_{\rm ax}$ throughout. By continuity and compactness, the two ergoregions are therefore already connected for some $d>d_{\rm ax}$. Since they are disconnected at sufficiently large separations and the off-axis circle is the only remaining critical set, their boundaries must first meet at $d=d_{\rm off}>d_{\rm ax}$.\smallskip

For $d$ sufficiently close to $d_{\rm ax}$ from above, the axial minimum lies within a bounded connected component of the sublevel set $K<d$, which shrinks to this minimum as $d\to d_{\rm ax}$. In the absence of intervening critical values, this cavity persists throughout $d_{\rm ax}<d<d_{\rm off}$. Moreover, since every bounded component of $K<d$ must contain a local minimum of $K$ and the axial minimum is unique, no additional cavities can exist. This completes the proof of part (ii) of Proposition~\ref{prop:merger_classification}.\smallskip

\begin{figure}[h!]
    \centering
    \includegraphics[width=0.9\linewidth]{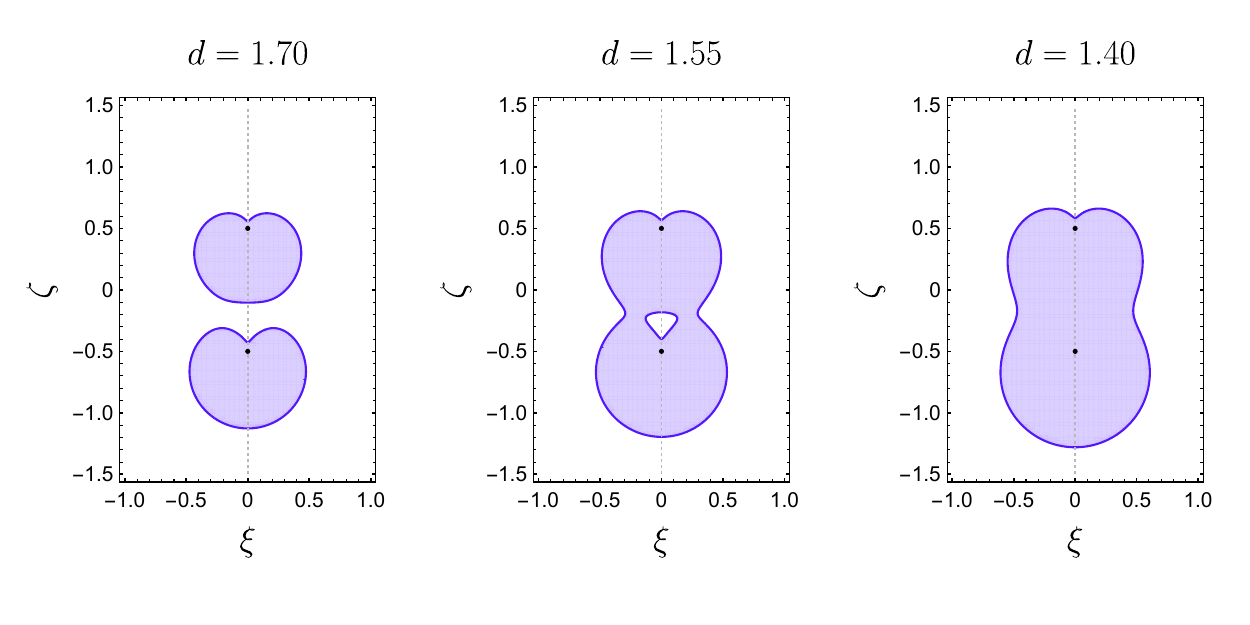}
    \caption{Evolution of the ergoregions for $j_1=j_2=0.45$, with $d_{\rm off}\approx1.575$ and $d_{\rm ax}\approx1.436$, in the $(\xi,\zeta)$ plane. From left to right: two disconnected ergoregions ($d=1.7>d_{\rm off}$), a connected ergoregion with a cavity created after the off-axis merger ($d_{\rm off}>d=1.55>d_{\rm ax}$), and a single connected ergoregion after the cavity closes ($d_{\rm ax}>d=1.4$). The shaded regions represent the ergoregions, while the black dots indicate the BH centers. For visualization, the meridional half-plane is reflected across the symmetry axis.}
    \label{fig:aligned_offaxis_merger}
\end{figure}

The corresponding merger sequence is illustrated in Fig.~\ref{fig:aligned_offaxis_merger} for $j_1=j_2=0.45$, for which $\delta^2=\frac{20}{19}(10-\sqrt{19})>1$, $d_{\rm ax}=1+\frac{\sqrt{19}}{10}$, and $d_{\rm off}\approx1.575$.\smallskip

\begin{figure}[h!]
    \centering
    \includegraphics[width=0.8\linewidth]{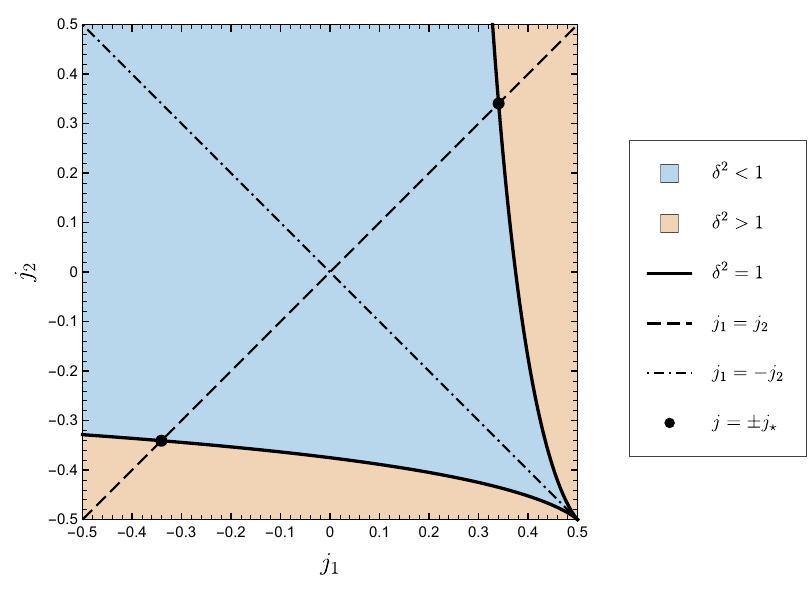}
    \caption{Merger regimes in the regular parameter space $|j_1|,|j_2|<1/2$. The boundary $\delta^2=1$ separates direct axial mergers
    ($\delta^2<1$) from off-axis mergers with an
    intermediate cavity ($\delta^2>1$). The dashed line indicates the $j_1=j_2$ family, while the dash-dotted line indicates the $j_1=-j_2$ family. The marked black points correspond to $j_1=j_2=\pm j_\star$.}
    \label{fig:aligned_parameter_space}
\end{figure}

The classification can be represented in the regular parameter space $(j_1,j_2)$, as shown in Fig.~\ref{fig:aligned_parameter_space}. The curves $\delta^2=1$ separate the two merger regimes. In particular, the family $j_1=-j_2$ lies entirely within the direct axial merger regime, since $\delta=0$, whereas along the equal-parameter family $j_1=j_2=j$, the transitions occur at $j=\pm j_\star$, where $j_\star=\frac12\sqrt{2\sqrt{3}-3}\approx0.341$.

\subsection{Ergosurface topology}

Away from the critical separations, a simple closed meridional level curve in $\xi>0$ would enclose a domain free of centers. Since $K=d$ on its boundary and $K$ cannot be constant in the interior, it would attain an interior extremum, contradicting the absence of off-axis extrema established in Sec.~\ref{subsec:aligned_off_axis}. Hence, each boundary component in the Euclidean base is generated by a meridional arc joining two points on the symmetry axis, where $K_\xi=0$ by axial symmetry and $K_\zeta\neq0$ by regularity. The surface thus closes smoothly and has topology $S^2$.\smallskip

To obtain the topology of the corresponding spatial ergosurfaces in five dimensions, we must include the $\psi$ direction, which, with the angular identifications introduced in Sec.~\ref{subsec:aligned_geometry}, defines an $S^1$ bundle over the three-dimensional Euclidean base with the centers removed. Since $g_{\psi\psi}=\mathcal H_-/\mathcal H_+>0$, the circle fibers do not collapse anywhere in the regular exterior. Therefore, the smooth bundle structure preserves the topology of the lift under deformations that do not cross a center. Consequently, a sphere enclosing one center can be deformed into a small sphere around it, whose lift has topology $S^3$. Similarly, a sphere enclosing both centers can be deformed into a large sphere in the asymptotic region, whose lift has topology $L(2,1)=S^3/\mathbb{Z}_2$. Finally, the cavity boundary encloses no center and its bundle extends smoothly over the enclosed ball. Since a ball is contractible, the bundle over it is trivial, giving the lifted topology $S^2\times S^1$.\smallskip

Combining the topology of these lifted surfaces with the merger classification of Proposition~\ref{prop:merger_classification}, we obtain the following sequences as the separation $d$ decreases.\smallskip

For $\delta^2\leq1$, the spatial ergosurface topology changes according to
\begin{equation}
    S^3\sqcup S^3\longrightarrow L(2,1).
    \label{eq:aligned_global_direct_topology}
\end{equation}

For $\delta^2>1$, the off-axis merger and subsequent disappearance of the cavity give
\begin{equation}
    S^3\sqcup S^3\longrightarrow
    L(2,1)\sqcup(S^2\times S^1)
    \longrightarrow L(2,1).
    \label{eq:aligned_global_cavity_topology}
\end{equation}
Nested ergosurfaces also occur in doubly spinning black rings, where a self-merger changes the exterior spatial ergosurface topology from $S^1\times S^2$ to two nested $S^3$ components~\cite{Elvang:2008qi,Durkee:2008an,Cortier:2010cc}, and in capped BHs of five-dimensional minimal supergravity, where a transition from a single $S^3$ ergosurface to two nested $S^3$ components produces an enclosed non-ergoregion~\cite{Suzuki:2024phv}. In contrast, the intermediate configuration in our binary consists of $L(2,1)$ and $S^2\times S^1$ components.

\section{On the nature of the cavity}
\label{sec:cavity_nature}

The non-ergoregion cavity identified in the previous section is a remarkable feature of the regular five-dimensional vacuum binary. Although similar bounded regions occur in other five-dimensional black-hole solutions, their geodesic properties remain largely unexplored. Since the stationary Killing vector $\partial_t$ remains timelike inside the cavity, static observers can exist within this region, raising the question of whether they can follow timelike geodesics.\smallskip

Concerning null geodesics, general existence theorems for light rings have been established for four-dimensional stationary BHs~\cite{Cunha:2020azh}, with extensions to multiple BH configurations and nonspherical horizon topologies~\cite{Cunha:2024ajc}, as well as to five-dimensional spacetimes~\cite{Tavlayan:2022hzl}. However, these results rely on assumptions, including nonextremality and asymptotic flatness, that do not directly apply to the present extremal binary, nor do they guarantee the existence of null orbits within the cavity.\smallskip

In this section, we first examine the existence of static timelike geodesics and then establish constructively that every regular bounded cavity admits a spatially closed null geodesic along the compact axial $\psi$-fiber. We prove its uniqueness within the axial fiber class and demonstrate its instability under perturbations along the symmetry axis. Finally, we extend our analysis to the broader class of null Killing geodesics, examining the role of both rotational directions.

\subsection{Static observer}
\label{subsec:static_observer}

For a static observer to follow a timelike geodesic, its proper acceleration must vanish ($a_\mu=0$). We show that this condition is necessarily satisfied at a unique position on the internal symmetry axis of every regular bounded cavity.\smallskip

Consider an observer following the integral curves of the stationary Killing vector $\partial_t$. Inside the cavity, where $g_{tt}<0$, its normalized five-velocity is
\begin{equation}
    u^\mu=\frac{(\partial_t)^\mu}{\sqrt{-g_{tt}}}.
\end{equation}
Using the Killing identity $X^\nu\nabla_\nu X_\mu =-\frac{1}{2}\nabla_\mu(X^\nu X_\nu)$, valid for any Killing vector $X^\mu$, the observer's proper acceleration becomes
\begin{equation}
    a_\mu=u^\nu\nabla_\nu u_\mu=\frac{1}{2}\nabla_\mu\ln(-g_{tt}).
    \label{eq:static_acceleration}
\end{equation}
Therefore, a static observer follows a timelike geodesic if and only if
\begin{equation}
    g_{tt}<0, \qquad \nabla_\mu g_{tt}=0.
    \label{eq:static_geodesic_condition}
\end{equation}
We now restrict to the cavity regime, defined by $\delta^2>1$ with $d_{\rm ax}<d<d_{\rm off}$. Let $\eta_-<\eta_+$ denote the intersections of the cavity boundary with the internal axis, determined by $K_{\rm ax}(\eta_{\pm})=d$. Along this axis, direct differentiation gives
\begin{equation}
    \partial_\eta g_{tt}=\frac{u^4}{4\mathcal{H}_+^2}\left[\bigl(\alpha^2+\beta^2+2(d-1)\bigr)\eta+\beta^2-\alpha^2\right].
    \label{eq:gtt_derivative}
\end{equation}
Since the prefactor is positive and $d>d_{\rm ax}>1$, Eq.~(\ref{eq:gtt_derivative}) has exactly one root,
\begin{equation}
    \eta_{\rm obs}=\frac{\alpha^2-\beta^2}{\alpha^2+\beta^2+2(d-1)}=\frac{\eta_++\eta_-}{2}.
    \label{eq:static_observer_position}
\end{equation}
The last equality follows from the quadratic equation obtained by multiplying $K_{\rm ax}(\eta)=d$ by $1-\eta^2$. Thus, $\eta_{\rm obs}$ lies strictly inside the axial cavity interval, where $g_{tt}<0$. Since the transverse derivatives also vanish at $(\xi,\zeta)=(0,\eta_{\rm obs}/2)$, the conditions in Eq.~\eqref{eq:static_geodesic_condition} are satisfied.\smallskip

We have demonstrated that every regular bounded cavity admits a static timelike geodesic at a unique axial position, located at the coordinate midpoint between its two boundary intersections.

\subsection{Closed photon orbit along the axial fiber}
\label{subsec:closed_photon_orbit}

Null geodesics in isolated five-dimensional Myers--Perry spacetimes have been extensively studied~\cite{Frolov:2003en,Kagramanova:2012hw,Bugden:2018uya,Novo:2024wyn,Novo:2024omj}. Geodesic motion has also been investigated in five-dimensional multi-BH configurations, including circular orbits in charged Majumdar--Papapetrou binaries~\cite{Igata:2020vlx}. In the context of ergoregion mergers, Ref.~\cite{Durkee:2008an} identified a zero-energy null geodesic at the pinching circle of the ergosurface of a doubly spinning black ring. Here, we instead investigate spatially closed null geodesics strictly inside the non-ergoregion cavity of our regular vacuum binary. Throughout this analysis, we assume $\delta^2>1$ and $d_{\rm ax}<d<d_{\rm off}$.\smallskip

To construct such an orbit, we consider a trajectory along the compact $\psi$-fiber at a fixed position on the internal symmetry axis, where the Killing field $\partial_\phi$ vanishes but the $\psi$-fiber remains nondegenerate. We require its tangent vector to be proportional to the Killing field $k=\partial_t+\Omega_\psi\partial_\psi$, where $\Omega_\psi$ is the constant angular velocity along the fiber.\smallskip

For the proposed trajectory to describe a photon orbit, two conditions must be satisfied: the tangent vector must be null and the motion must be geodesic. These require, respectively,
\begin{equation}
    k^\mu k_\mu=0,\qquad k^\nu\nabla_\nu k^\mu=0.
    \label{eq:axial_photon_orbit_conditions}
\end{equation}
Since the only spatial motion is along the compact $\psi$-fiber with periodicity $\psi\sim\psi+4\pi$, these conditions also guarantee spatial closure.\smallskip

We begin by imposing the null condition,
\begin{equation}
    k^\mu k_\mu=g_{tt}+2\Omega_\psi g_{t\psi}+\Omega_\psi^2 g_{\psi\psi}=0,
    \label{eq:axial_photon_null_condition}
\end{equation}
whose two solutions, which determine the two locally null angular directions, are
\begin{equation}
    \Omega_{\psi}^{\pm}=\frac{u\pm\sqrt{\mathcal{H}_+}}{1+u\pm\sqrt{\mathcal{H}_+}}.
    \label{eq:axial_angular_velocities}
\end{equation}

Turning to the geodesic condition, we use the Killing identity introduced in the previous subsection. Since $k$ is a Killing vector for constant $\Omega_\psi$, geodesic motion requires $\nabla^\mu(k^\nu k_\nu)=0$, which reduces to
\begin{equation}
    \frac{\partial(k^\mu k_\mu)}{\partial \eta}\bigg|_{\Omega_\psi=\mathrm{const.}}=0,
    \label{eq:axial_photon_geodesic_2}
\end{equation}
since the metric is independent of $t,\phi,\psi$, and the transverse derivatives vanish on the regular symmetry axis.\smallskip

Defining $S(\eta,\Omega_\psi)=\left.k^\mu k_\mu\right|_{\xi=0,\,\zeta=\eta/2}$, the two solutions in Eq.~\eqref{eq:axial_angular_velocities} satisfy $S(\eta,\Omega_\psi^{\pm}(\eta))=0$, which upon differentiation gives
\begin{equation}
    \left.\left(\partial_\eta S+\partial_{\Omega_\psi}S\frac{d\Omega_\psi^\pm}{d\eta}\right)\right|_{\Omega_\psi=\Omega_\psi^\pm(\eta)}=0.
\end{equation}
Since
\begin{equation}
    \partial_{\Omega_\psi}S\big|_{\Omega_\psi^{\pm}}=\pm\frac{2}{\sqrt{\mathcal{H}_+}}\neq 0,
    \label{eq:axial_photon_angular_derivative}
\end{equation}
the geodesic condition is equivalent to
\begin{equation}
    \frac{d\Omega_\psi^{\pm}}{d\eta}=0.
    \label{eq:axial_photon_stationary_condition}
\end{equation}
Therefore, finding an axial null geodesic reduces to identifying a stationary point of either branch.\smallskip

Focusing on the negative branch, we consider the portion of the internal axis within the cavity, $\eta_-<\eta<\eta_+$. Introducing $q(\eta)=\sqrt{\mathcal{H}_+}-u(\eta)$, the conditions $g_{tt}<0$ inside the cavity and $\mathcal{H}_->0$ by regularity imply $u<\sqrt{\mathcal{H}_+}<1+u$, and hence $0<q<1$. Moreover, at the axial cavity boundaries, $g_{tt}=0$ implies $\mathcal{H}_+=u^2$, so $q(\eta_\pm)=0$. Therefore, the angular velocity can be written as
\begin{equation}
    \Omega_\psi^{-}(\eta)=-\frac{q(\eta)}{1-q(\eta)}.
    \label{eq:axial_photon_q_function}
\end{equation}
Consequently, $\Omega_\psi^{-}(\eta_\pm)=0$, while $\Omega_{\psi}^{-}(\eta)<0$ for $\eta_-<\eta<\eta_+$. By continuity, $\Omega_\psi^{-}$ must attain at least one interior minimum at some $\eta_{\gamma}\in(\eta_-,\eta_+)$, where the geodesic condition in Eq.~\eqref{eq:axial_photon_stationary_condition} is satisfied.\smallskip

Denoting $\Omega_{\gamma}\equiv\Omega_\psi^-(\eta_{\gamma})$, the corresponding null geodesic is described by
\begin{equation}
    \xi(t)=0,\qquad \zeta(t)=\frac{\eta_{\gamma}}{2},\qquad\psi(t)=\psi_0+\Omega_{\gamma}(t-t_0),
    \label{eq:axial_photon_trajectory}
\end{equation}
with coordinate-time period
\begin{equation}
    T_{\gamma}=\frac{4\pi}{|\Omega_{\gamma}|}.
\end{equation}
Therefore, we have demonstrated that every regular bounded cavity necessarily admits at least one spatially closed null geodesic along its axial $\psi$-fiber.\smallskip

In Appendix~\ref{app:uniqueness_instability_exclusion_orbit}, we complete the analysis by proving the uniqueness and nondegeneracy of this orbit within the axial fiber class, excluding additional orbits associated with the positive angular-velocity branch, and demonstrating its instability under null perturbations along the symmetry axis.\smallskip

The axial fiber orbit also admits a four-dimensional interpretation through Kaluza--Klein reduction along the compact $\psi$-direction, as detailed in Appendix~\ref{app:kk_reduction}: five-dimensional null geodesics carrying nonzero momentum along the fiber correspond to massive, charged particles in the reduced spacetime~\cite{PoncedeLeon:2002xr,Baptista:2024uyc}. Indeed, the axial orbit, which projects onto a fixed spatial point of the reduced geometry, describes a negatively charged particle in static equilibrium, where the Kaluza--Klein electric force balances the gravitational and scalar forces. Since its static energy per unit absolute charge is $\varepsilon_{\rm stat}/|L_\psi|=-\Omega_\psi^-$, the nondegenerate minimum of $\Omega_\psi^-$ at $\eta_\gamma$ corresponds to a nondegenerate maximum of the static energy at fixed charge, accounting for the axial instability in the reduced description.\smallskip

\begin{figure}[h!]
    \centering
    \includegraphics[width=0.9\linewidth]{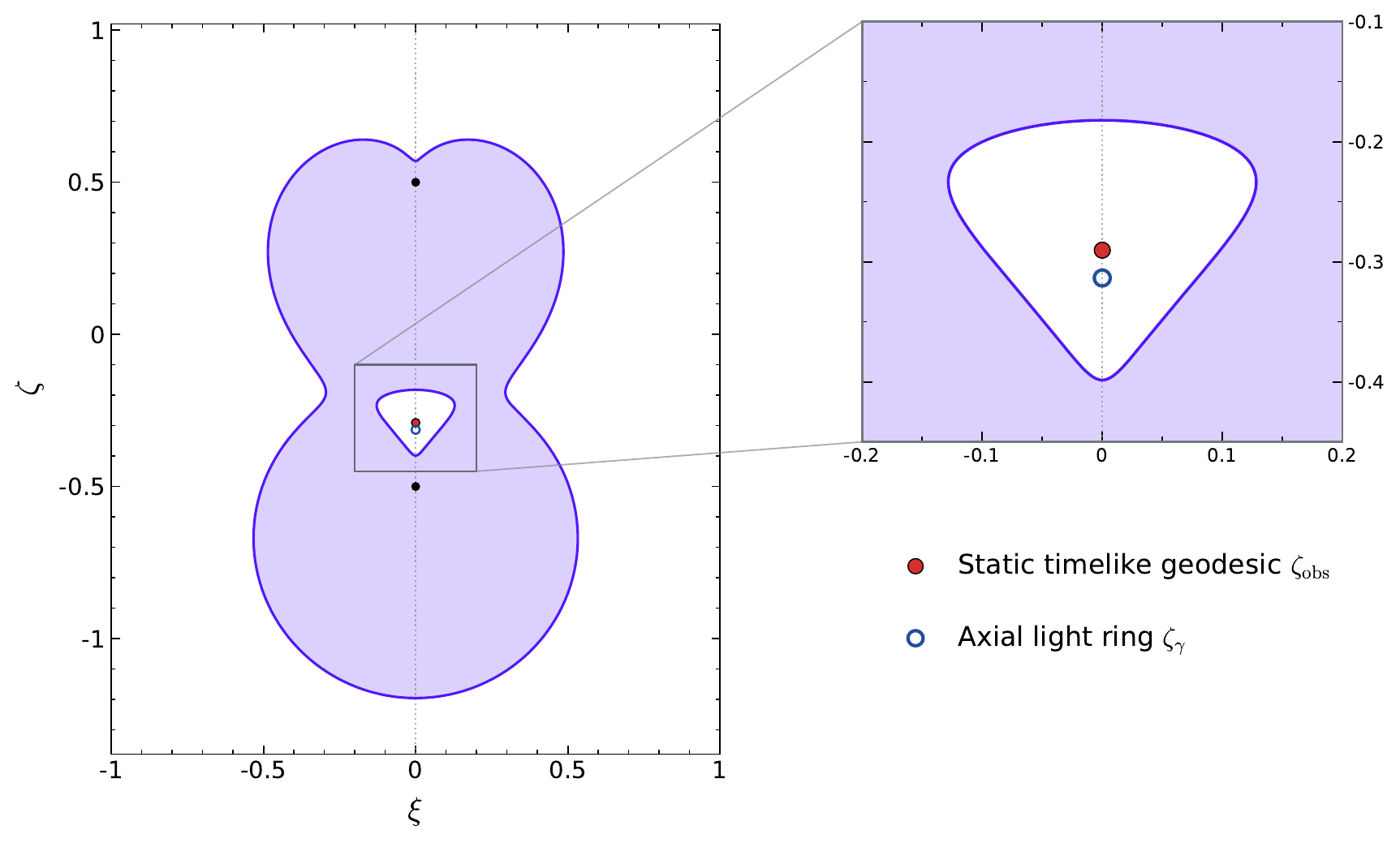}
    \caption{Detailed view of the non-ergoregion cavity for $j_1=j_2=0.45$ and $d=1.55$, in the $(\xi,\zeta)$ plane. The shaded region represents the ergoregion, while the white interior corresponds to the cavity. The marked axial positions indicate the static timelike geodesic at $\zeta_{\rm obs}=\eta_{\rm obs}/2\approx-0.290$ (red) and the spatially closed null geodesic along the compact $\psi$-fiber at $\zeta_\gamma=\eta_\gamma/2\approx -0.314$ (blue ring). For visualization, the meridional half-plane is reflected across the symmetry axis.}
    \label{fig:ergo_cavity_zoom}
\end{figure}

As an illustration, Fig.~\ref{fig:ergo_cavity_zoom} shows the cavity for $j_1=j_2=0.45$ and $d=1.55$, together with the axial positions of the static timelike geodesic and the spatially closed null geodesic.

\subsection{Null Killing geodesics}
\label{subsec:null_killing_geodesics}

The null geodesic constructed in Sec.~\ref{subsec:closed_photon_orbit} is generated by a linear combination of the stationary and axial fiber Killing fields. We now extend the analysis to general linear combinations of the three commuting Killing fields of the spacetime, allowing motion along either or both rotational directions at fixed meridional coordinates. We therefore consider trajectories whose tangent vector is proportional to
\begin{equation}
    k=\partial_t+\Omega_\psi\partial_\psi
    +\Omega_\phi\partial_\phi,
    \label{eq:general_null_killing_vector}
\end{equation}
where $\Omega_\psi$ and $\Omega_\phi$ are constant angular velocities.\smallskip

We distinguish between pure angular motion, involving only one rotational direction, and mixed angular motion, involving both. Our main results concerning the existence of these orbits within the cavity are summarized in the following proposition.\smallskip

\begin{proposition}[Null Killing geodesics in the cavity]
\label{prop:cavity_killing_orbits}
For $\delta^2>1$ and $d_{\rm ax}<d<d_{\rm off}$:
\begin{enumerate}
    \item[(i)] Null Killing geodesics with $\Omega_\phi=0$ exist only on the symmetry axis, where the spatially closed orbit constructed in Sec.~\ref{subsec:closed_photon_orbit} is unique.

    \item[(ii)] Null Killing geodesics with $\Omega_\psi=0$ do not exist.

    \item[(iii)] The axial $\psi$-fiber orbit admits two distinct local analytic continuations into off-axis null Killing geodesics with $\Omega_\psi\Omega_\phi\neq0$.
\end{enumerate}
\end{proposition}

\subsubsection{Pure angular motion}
\label{subsubsec:pure_angular_motion}

We first establish the restrictions on pure angular motion stated in parts (i) and (ii) of Proposition~\ref{prop:cavity_killing_orbits}. For this purpose, it is convenient to introduce the rescaled Killing norm
\begin{equation}
    F\equiv\frac{d^2\mathcal H_+}{U}k^2=(d+U-K)k^2.
    \label{eq:rescaled_killing_norm}
\end{equation}
Since the rescaling factor is strictly positive, the null and geodesic conditions are equivalent, at off-axis points, to
\begin{equation}
    F=0,\qquad
    \partial_\lambda F=0,\qquad
    \partial_\mu F=0,
    \label{eq:offaxis_null_geodesic_conditions}
\end{equation}
where the derivatives are evaluated at fixed angular velocities.\smallskip

A useful property of the bounded cavity is that
\begin{equation}
    \partial_\lambda K>0
    \label{eq:cavity_radial_monotonicity}
\end{equation}
throughout its off-axis interior. This follows from the boundedness of the cavity and the radial behaviour of $K$, as demonstrated in Appendix~\ref{app:pure_radial}.\smallskip

\paragraph{Pure $\psi$-fiber motion.}

For $\Omega_\phi=0$, the rescaled Killing norm becomes
\begin{equation}
    F_\psi=K(1-\Omega_\psi)^2-d(1-\Omega_\psi^2)+\frac{d^2\Omega_\psi^2}{U}.
    \label{eq:rescaled_psi_norm}
\end{equation}
Its radial derivative satisfies
\begin{equation}
    \partial_\lambda F_\psi=(1-\Omega_\psi)^2\partial_\lambda K-\frac{d^2\Omega_\psi^2}{U^2}\partial_\lambda U>0,
    \label{eq:rescaled_psi_derivative}
\end{equation}
since $\partial_\lambda K>0$ and $\partial_\lambda U<0$. This contradicts Eq.~\eqref{eq:offaxis_null_geodesic_conditions}, excluding pure fiber null Killing geodesics away from the symmetry axis. Together with the axial uniqueness established in Appendix~\ref{app:uniqueness_instability_exclusion_orbit}, this proves part (i) of Proposition~\ref{prop:cavity_killing_orbits}.\smallskip

\paragraph{Pure $\phi$-motion.}

For $\Omega_\psi=0$, the rescaled Killing norm takes the form
\begin{equation}
    F_\phi=K-d-2G\Omega_\phi+H\Omega_\phi^2,
    \label{eq:rescaled_phi_norm}
\end{equation}
where we have introduced
\begin{equation}
    G=-\frac{d^2\mathcal H_+}{U}g_{t\phi},\qquad
    H=\frac{d^2\mathcal H_+}{U}g_{\phi\phi}.
    \label{eq:phi_auxiliary_functions}
\end{equation}
Differentiating at fixed $\Omega_\phi$ and subsequently imposing $F_\phi=0$, we obtain
\begin{equation}
    \partial_\lambda F_\phi\big|_{F_\phi=0}=\partial_\lambda K+(d-K)\frac{\partial_\lambda G}{G}+\Omega_\phi^2G\,\partial_\lambda\left(\frac{H}{G}\right).
    \label{eq:rescaled_phi_derivative}
\end{equation}
Without loss of generality, we take $A>0$, for which Appendix~\ref{app:pure_phi} establishes $G>0$, $\partial_\lambda G>0$, and $\partial_\lambda(H/G)>0$ throughout the off-axis cavity. Together with $K<d$ and Eq.~\eqref{eq:cavity_radial_monotonicity}, these inequalities imply $\partial_\lambda F_\phi>0$ where $F_\phi=0$, again contradicting the geodesic condition. On the internal axis, $\partial_\phi$ vanishes and $\partial_t$ is timelike, so pure azimuthal null Killing orbits are also excluded there.\smallskip

This completes the proof of parts (i) and (ii) of Proposition~\ref{prop:cavity_killing_orbits}. Consequently, any off-axis null Killing geodesic within the cavity, if it exists, must involve both rotational directions.

\subsubsection{Mixed angular motion}
\label{subsubsec:mixed_angular_motion}

To establish part (iii) of Proposition~\ref{prop:cavity_killing_orbits}, we examine whether the axial $\psi$-fiber orbit admits off-axis continuations involving both rotational directions. To this end, we introduce the transverse coordinate $\chi=\xi^2$, which allows the transverse geodesic condition to have a nontrivial analytic limit at the symmetry axis. For $\chi>0$, the null-geodesic conditions become
\begin{equation}
    k^2=0,\qquad\partial_\zeta k^2=0,\qquad\partial_\chi k^2=0,
    \label{eq:mixed_orbit_conditions}
\end{equation}
where the derivatives are taken at fixed angular velocities.\smallskip

At $\chi=0$, the first two conditions are satisfied by the axial orbit at $\zeta=\zeta_\gamma$ and $\Omega_\psi=\Omega_\gamma$, independently of $\Omega_\phi$, since $\partial_\phi$ vanishes on the internal axis. For possible off-axis continuations, the third condition must also hold as $\chi\to0^+$, constraining the limiting values of $\Omega_\phi$. Evaluating $\partial_\chi k^2$ at fixed angular velocities and using the axial nullity and stationarity conditions, we obtain
\begin{equation}
    \left.\partial_\chi k^2\right|_\gamma=\left.\left[d^2\mathcal H_+\Omega_\phi^2+(1-\Omega_\gamma)\Omega_\phi\partial_\zeta U\right]\right|_\gamma+C_\gamma=0,
    \label{eq:mixed_transverse}
\end{equation}
where the subscript $\gamma$ denotes evaluation at $(\chi,\zeta,\Omega_\psi)=(0,\zeta_\gamma,\Omega_\gamma)$, leaving $\Omega_\phi$ free, and $C_\gamma>0$, as demonstrated in Appendix~\ref{app:mixed_angular_motion}.\smallskip

To determine whether Eq.~(\ref{eq:mixed_transverse}) admits real
solutions for $\Omega_\phi$, we compute its discriminant,
\begin{equation}
    \Delta_\gamma
    =\left.(1-\Omega_\gamma)^2(\partial_\zeta U)^2\right|_\gamma
     -4d^2\left.\mathcal H_+\right|_\gamma C_\gamma
    =\left.d^2\mathcal H_+\partial_\zeta^2 k^2\right|_\gamma>0.
    \label{eq:mixed_discriminant}
\end{equation}
The last inequality follows from the nondegenerate minimum of
$\Omega_\psi^-$ established in Eq.~(\ref{eq:axial_orbit_nondegeneracy}), using the relation derived in Eq.~(\ref{eq:mixed_axial_curvature}). 
Consequently, the transverse equation admits two distinct nonzero real roots $\Omega_{\phi,\gamma}^{\pm}$, corresponding to two possible off-axis continuations of the same axial $\psi$-fiber orbit.\smallskip

To establish their existence, we consider the Jacobian of Eq.~(\ref{eq:mixed_orbit_conditions}) with respect to $(\zeta,\Omega_\psi,\Omega_\phi)$. As detailed in Appendix~\ref{app:mixed_angular_motion}, its evaluation at each root gives
\begin{equation}
    J_\pm\equiv
    \left.
    \det\frac{\partial(k^2,\partial_\zeta k^2,\partial_\chi k^2)}
             {\partial(\zeta,\Omega_\psi,\Omega_\phi)}
    \right|_{\gamma,\pm}
    =\pm2d\left(\left.\partial_\zeta^2 k^2\right|_\gamma\right)^{3/2}
    \neq0,
    \label{eq:mixed_jacobian}
\end{equation}
The analytic implicit-function theorem therefore guarantees two distinct local analytic families of off-axis null Killing geodesics with $\Omega_\psi\Omega_\phi\neq0$, both approaching the axial orbit as $\chi\to0^+$. Since the axial orbit lies strictly inside the cavity, these families remain within it for sufficiently small $\chi>0$. This completes the proof of part (iii) of Proposition~\ref{prop:cavity_killing_orbits}.\smallskip

We finally note that the spatial trajectory of each mixed null Killing geodesic lies on a two-torus and is closed if and only if $2\Omega_\phi/\Omega_\psi\in\mathbb{Q}$.

\section{Discussion and conclusions}
\label{sec:conclusions}

We have obtained a complete analytical classification of ergoregion mergers in the aligned binary of extremal five-dimensional Myers--Perry BHs belonging to the regular multicentered vacuum family of Ref.~\cite{Tomizawa:2026soz}. By expressing the ergosurfaces as level sets of a separation-independent function, we have related the possible transitions to its critical points and circles. This formulation allows us to follow the ergoregions throughout the regular parameter domain and to determine how their connectivity changes as the separation varies within the stationary family.\smallskip

The qualitative distinction between the two merger mechanisms is governed by the single combination $\delta$ of the individual dipole parameters. For $\delta^2<1$, the ergoregions merge directly through an axial saddle at $d=d_{\rm ax}$. For $\delta^2>1$, the axial critical point becomes a local minimum, and a unique off-axis critical circle determines the first contact at $d=d_{\rm off}>d_{\rm ax}$. The merged ergoregion then encloses a bounded non-ergoregion cavity for $d_{\rm ax}<d<d_{\rm off}$, which disappears through the subsequent axial transition. The boundary $\delta^2=1$ corresponds to a degenerate contact: the off-axis critical circle collapses onto the axis, and the leading transverse behaviour becomes quartic, with the meridional ergosurface branches meeting tangentially. The classification of all admissible critical sets establishes that these exhaust the merger sequences of the aligned family.\smallskip

The local geometry of the mergers also depends on the dipole parameters. The axial merger angle decreases from $2\arctan(1/\sqrt{2})\approx70.53^\circ$ at $\delta=0$ to zero as $\delta^2\to1^-$. For off-axis mergers, the supremum is $\Theta_{\rm sup}\approx67.591^\circ$, approached as $j_1=j_2\to\pm1/2$. These results give an explicit characterization of the parameter dependence anticipated by the loss of merger-angle universality in geometries with rotation in more than one plane~\cite{Elvang:2008qi}.\smallskip

Away from the critical separations, the compact angular fiber plays a central role in determining the global topology of the spatial ergosurfaces. Although each regular boundary component in the three-dimensional base has topology $S^2$, the topology of its lift depends on the number of BH centers it encloses. The initially disconnected ergosurfaces each have topology $S^3$, while their merger gives rise to a common outer ergosurface with lens-space topology $L(2,1)$. In the cavity regime, the resulting connected ergoregion encloses an inner ergosurface of topology $S^2\times S^1$, as the fiber bundle is trivial over the region enclosed by the cavity boundary. After the cavity closes, only the outer lens-space ergosurface remains. Throughout these transitions, the two event horizons remain disconnected.\smallskip

The formation of a bounded non-ergoregion cavity is not merely a topological phenomenon, but also has consequences for the geodesic structure of the spacetime. For timelike motion, we have shown that every regular bounded cavity admits a static timelike geodesic at a unique position on its internal symmetry axis, allowing an observer to remain at a fixed spatial position without proper acceleration. This axial position coincides with the coordinate midpoint between the two intersections of the cavity boundary with the symmetry axis.\smallskip

For null motion, we have proved that every regular bounded cavity admits a spatially closed null geodesic along the compact $\psi$-fiber on its internal symmetry axis. We further establish that this orbit is unique among null Killing geodesics involving a single rotational direction throughout the cavity, excluding pure $\phi$-motion and off-axis pure $\psi$-motion, and demonstrate its instability under null perturbations along the symmetry axis. Finally, we show that the axial orbit is the common limit of two distinct local analytic families of off-axis null Killing geodesics involving both rotational directions.\smallskip

What makes the $\psi$-fiber special? Unlike the azimuthal direction, it remains nondegenerate on the internal axis. The Kaluza--Klein reduction presented in Appendix~\ref{app:kk_reduction} sheds further light on its physical significance: the axial orbit describes an effectively massive, negatively charged particle in static equilibrium. The balance between the gravitational, electric and scalar forces occurs at a maximum of the static energy at fixed charge, naturally accounting for the axial instability established above.\smallskip

Several questions remain open. A natural extension of the present work would be to consider binaries with nonaligned dipole configurations, as well as configurations with more than two BH centers, and investigate how the merger mechanisms and the resulting ergosurface topologies are modified. Within the aligned binary itself, an interesting question is whether the instability of the axial photon orbit reflects a more general property of the cavity. Can stable null geodesics exist within the cavity, or can their existence be ruled out altogether? In this regard, it would be worthwhile to explore whether the topological-charge arguments of Refs.~\cite{Cunha:2017qtt,Cunha:2020azh} can be adapted to a region bounded by an ergosurface. Beyond stability, one may also investigate whether null geodesic motion within the cavity exhibits chaotic behaviour, as observed in four-dimensional BH binaries~\cite{Shipley:2016omi}. What implications might these properties have for wave propagation? Stable trapping, for instance, has been associated with slowly decaying perturbations and possible nonlinear instabilities in other spacetimes~\cite{Cardoso:2014sna,Keir:2014oka}. In particular, one may ask whether an extension of the eikonal correspondence~\cite{Cardoso:2008bp} relates the Lyapunov exponent of the axial orbit to characteristic timescales of wave modes associated with the cavity. Finally, the presence of a bounded non-ergoregion surrounded by an ergoregion raises the question of whether such a geometry can support trapped or superradiantly amplified modes, a possibility motivated by the ergoregion instability of horizonless spacetimes~\cite{Friedman:1978ygc}. Addressing these questions would provide a deeper understanding of the connection between ergoregion topology, null geodesic motion, and the dynamical properties of higher-dimensional vacuum BHs.

\section*{Acknowledgments}
The work of E.\ M.\ A. has been supported by the grant CNS2022-135880. M.\ J.\ R.\ acknowledges support from the U.S.\ National Science Foundation through grant PHY-2012036 during the initial stages of this work. M.\ J.\ R.\ also thanks the Mitchell Family Foundation for its hospitality at the Cook's Branch Workshop during parts of this work. The work of S.\ R.\ H.\ is supported by FPI Grant No.\ PREP2022-000805, funded by MCIN/AEI/10.13039/501100011033. S.\ R.\ H.\ also acknowledges partial financial support by the grants PID2022-137127NB-I00, PID2025-172338NB-I00 and PID2025-171019NB-C21 funded by MICIU/AEI/10.13039/501100011033.
This publication has been funded within the framework of the R\&D\&I Project CEX2025-001574-S, funded by MICIU/AEI/10.13039/501100011033. The research presented in this publication falls within the research line Strings and Quantum Gravity (Gravity/Strings).

\newpage
\bibliographystyle{utphys}
\bibliography{references2}

\appendix

\clearpage
\section{Optimal bound on the off-axis merger angle}
\label{app:offaxis_angle_bound}

Here we determine the supremum of the off-axis merger angle $\Theta_{\rm off}$ over the regular parameter space, $|j_1|,|j_2|<1/2$.

\subsection{Angle and critical-point coordinates}

Let $H_{\rm mer}$ denote the Euclidean meridional Hessian of $K$ at the off-axis critical point. Equation~(\ref{eq:offaxis_merger_angle}) can then be equivalently expressed as
\begin{equation}
    \tan^2\Theta_{\rm off}=-\frac{4\det H_{\rm mer}}{(\operatorname{Tr}H_{\rm mer})^2}.
    \label{eq:app_angle_invariants}
\end{equation}
Returning to prolate coordinates, where the stationary-point equations have already been solved for $A$ and $B$ in terms of $(\lambda,\mu)$, and accounting for the Euclidean meridional metric, we obtain the Hessian invariants as
\begin{align}
    \operatorname{Tr}H_{\rm mer}&=\frac{4}{\lambda^2-\mu^2}\left[(\lambda^2-1)K_{\lambda\lambda}+(1-\mu^2)K_{\mu\mu}\right]\bigg|_{\rm c},\\[2mm]
    \det H_{\rm mer}&=\frac{16(\lambda^2-1)(1-\mu^2)}{(\lambda^2-\mu^2)^2}\left[K_{\lambda\lambda}K_{\mu\mu}-K_{\lambda\mu}^2\right]\bigg|_{\rm c},
    \label{eq:app_euclidean_invariants}
\end{align}
where the derivatives are taken at fixed $A$ and $B$, before substituting their critical-point expressions from Eqs.~(\ref{eq:aligned_Ac}) and (\ref{eq:aligned_Bc}), respectively.

Omitting the subscript $\mathrm c$ on the critical-point coordinates, simplification for $\mathcal M(\lambda,\mu)\equiv\tan^2\Theta_{\rm off}$ gives
\begin{align}
    \mathcal M(\lambda,\mu)&=\frac{3\lambda^2(\lambda^2-1)(1-\mu^2)\left[\lambda^2(\lambda^2-1)(\lambda^2-3)^2+\mu^2(-5\lambda^6+47\lambda^4+45\lambda^2+9)\right]}{(\lambda^2-3)^2\left[\lambda^2(\lambda^2-1)+(3\lambda^2+1)\mu^2\right]^2}.
    \label{eq:app_angle_F}
\end{align}
Since $0<\Theta_{\rm off}<90^\circ$, maximizing the angle is equivalent to maximizing $\mathcal M$.

\subsection{Admissible domain}
Since $\mathcal M$ is even in $\mu$, we may restrict the domain established in Eq.~(\ref{eq:aligned_offaxis_domain}) to $0<\mu<1$, where $A_{\rm c}<0$. The regularity conditions can be expressed as
\begin{equation}
    1+A_{\rm c}\mp B_{\rm c}=\frac{\mathcal S_\pm(\lambda,\mu)}{(\lambda\mp\mu)^2(\lambda^2-3)}>0,
\end{equation}
where
\begin{align}
    \mathcal S_+(\lambda,\mu)&=\left[\lambda^2-3+3\lambda(\lambda^2+1)\right]\mu^2+2\lambda\left[2\lambda^3-(\lambda^2-3)\right]\mu+\lambda^2(\lambda^2-3)(1+\lambda),\\[2mm]
    \mathcal S_-(\lambda,\mu)&={}\mathcal S_+(-\lambda,\mu).
\label{eq:app_gpm}
\end{align}
Since $\lambda^2-3<0$ for $1<\lambda<\sqrt{3}$, these conditions are equivalent to $\mathcal S_\pm(\lambda,\mu)<0$. Viewed as quadratic polynomials in $\mu$, $\mathcal S_\pm$ each has exactly one positive root, denoted by $\mu_\pm(\lambda)$. Their signs imply
\begin{equation}
    \mathcal S_-<0\iff\mu>\mu_-(\lambda),\qquad
    \mathcal S_+<0\iff\mu<\mu_+(\lambda).
\end{equation}
Thus, regularity requires $\mu_-(\lambda)<\mu<\mu_+(\lambda)$, provided that the boundary roots are correctly ordered. As $\lambda\to1^+$, we have $\mu_-\to0$ and $\mu_+\to\sqrt2-1$, confirming this ordering. Since both roots vary continuously, their ordering can only change where $\mathcal S_-=\mathcal S_+=0$. To this end, eliminating $\mu$ from these equations yields
\begin{equation}
    \mathcal P(\lambda)=12\lambda^{10}+21\lambda^8-20\lambda^6-18\lambda^4-27=0.
    \label{eq:app_endpoint_poly}
\end{equation}
This polynomial has a unique root, $\lambda_b\approx1.133$ inside $1<\lambda<\sqrt{3}$, since $\mathcal P'(\lambda)>0$ and $\mathcal P(1)<0<\mathcal P(\sqrt{3})$. The corresponding value $\mu_b$ is given by
\begin{equation}
    \mu_b=\frac{\lambda_b^2(9-\lambda_b^4)}{6\lambda_b^6+7\lambda_b^4-6\lambda_b^2+9}\approx0.369.
    \label{eq:app_mu_star}
\end{equation}
Moreover, as $\lambda\to\sqrt3^-$, the limits $\mu_-\to\sqrt3$ and $\mu_+\to0$ confirm the reversed ordering. Therefore, the admissible domain is
\begin{equation}
    1<\lambda<\lambda_b,\qquad\mu_-(\lambda)<\mu<\mu_+(\lambda).
    \label{eq:app_domain}
\end{equation}

\subsection{Maximization}
To maximize $\mathcal M(\lambda,\mu)$ over the admissible domain, we examine its interior and boundaries separately.\smallskip

An interior maximum would require $\partial_\lambda \mathcal M=\partial_\mu \mathcal M=0$. For fixed $\lambda$, the condition $\partial_\mu \mathcal M=0$ admits at most one solution with $\mu>0$, given by
\begin{equation}
    \mu_0^2(\lambda)=\frac{\lambda^2(\lambda^2-1)(\lambda^4-6\lambda^2-3)(\lambda^4+10\lambda^2-3)}{13\lambda^{10}-109\lambda^8-94\lambda^6-122\lambda^4-63\lambda^2-9}.
\end{equation}
Along this branch, defining $\mathcal M_0(\lambda)\equiv \mathcal M(\lambda,\mu_0(\lambda))$, differentiation gives
\begin{align}
    \mathcal M_0'(\lambda)&=\frac{3(\lambda^4+3)(14\lambda^2+3-\lambda^4)(6\lambda^2+3-\lambda^4)(\lambda^4+10\lambda^2-3)\left(\lambda^8-12\lambda^6+62\lambda^4+36\lambda^2+9\right)}{16\lambda^3(3-\lambda^2)^3(1+\lambda^2)^3(3+8\lambda^2-\lambda^4)^2}>0,
\end{align}
By the chain rule, $\mathcal M_0'(\lambda)=\mathcal M_\lambda(\lambda,\mu_0(\lambda))>0$, implying that no stationary points exist.\smallskip

For the boundaries $\mu=\mu_\pm(\lambda)$, implicit differentiation of $\mathcal M$ along $\mathcal S_\pm=0$ yields
\begin{equation}
    \frac{d \mathcal M(\lambda,\mu)}{d\lambda}\bigg|_{\mathcal S_\pm=0}=\frac{\mathcal M_\lambda(\lambda,\mu)\cdot(\mathcal S_\pm(\lambda,\mu))_\mu-\mathcal M_\mu(\lambda,\mu)\cdot(\mathcal S_\pm(\lambda,\mu))_\lambda}{(\mathcal S_\pm(\lambda,\mu))_\mu}.
    \label{eq:app_boundary_derivative}
\end{equation}
Let $\mathcal N_\pm(\lambda,\mu)$ denote the polynomial numerators after simplification in Eq.~(\ref{eq:app_boundary_derivative}). Eliminating $\mu$ between $\mathcal S_\pm=0$ and $\mathcal N_\pm=0$, we obtain two resultants. After removing factors that do not vanish in the admissible interval $1<\lambda<\lambda_b$, we are left with the 32-degree polynomials $\mathcal W(\pm\lambda)$. In the ancillary \textsc{Mathematica} file accompanying this work~\cite{MierAlonso:2026supplementary}, we provide the explicit polynomial and verify that $\mathcal W(\pm\lambda)$ has no roots in this interval, as well as the positivity of both boundary derivatives at a reference point within it. By continuity, these derivatives remain strictly positive, and consequently $\mathcal M$ increases along both boundaries towards $(\lambda_b,\mu_b)$.\smallskip

Finally, for the remaining boundary, as $\lambda\to1^+$ for fixed $\mu\neq0$, the function $\mathcal{M}$ vanishes. At the corner $(\lambda,\mu)=(1,0)$ the limit depends on the path of approach. However, for fixed $\lambda$ sufficiently close to $1$, the function $\mathcal{M}$ is continuous on $0\leq\mu\leq1$, with $\mathcal{M}(\lambda,0)=3$ and $\mathcal{M}(\lambda,1)=0$, and its only possible interior extremum is located at $\mu_0(\lambda)$. Direct substitution yields
\begin{equation}
    \lim_{\lambda\to1^+}\max_{0\leq\mu\leq1}\mathcal{M}(\lambda,\mu)=\lim_{\lambda\to1^+}\mathcal{M}_0(\lambda)=\frac{27}{5}<\mathcal{M}(\lambda_b,\mu_b)\approx5.881.
\end{equation}

Therefore, the supremum is approached at $(\lambda_b,\pm\mu_b)$, corresponding to $j_1=j_2=\mp1/2$, where
\begin{equation}
    \Theta_{\rm sup}=\arctan\sqrt{\mathcal M(\lambda_b,\mu_b)}\simeq67.591^\circ.
    \label{eq:app_optimal_angle}
\end{equation}
\newpage
\section{Uniqueness and instability of the orbit}
\label{app:uniqueness_instability_exclusion_orbit}

Here we complete the analysis of the spatially closed null geodesic constructed in Sec.~\ref{subsec:closed_photon_orbit}. We establish its uniqueness within the class of axial $\psi$-fiber orbits, exclude additional solutions associated with the positive angular-velocity branch, and demonstrate its instability under longitudinal null perturbations. Throughout this appendix, we assume the cavity conditions, $\delta^2>1$ and $d_{\rm ax}<d<d_{\rm off}$, and we denote the derivatives with respect to $\eta$ by primes.

\subsection{Uniqueness}
\label{app:uniqueness}

The uniqueness proof proceeds by examining the nature of the stationary points of the negative angular-velocity branch. As follows from Eqs.~(\ref{eq:axial_photon_stationary_condition}--\ref{eq:axial_photon_q_function}), these coincide with the stationary points of $q(\eta)$. Along the internal axis, we express $\mathcal{H}_+$ as 
\begin{equation}
    \mathcal{H}_+(\eta)=u^2+\frac{u}{d}[d-K_{\rm ax}(\eta)], \qquad u=\frac{4}{d(1-\eta^2)},
\end{equation}
with $K_{\rm ax}$ given by Eq.~(\ref{eq:aligned_axis_K}). Using $q=\sqrt{\mathcal{H}_+}-u$, we obtain
\begin{equation}
    \frac{d^2(1-\eta^2)}{4}q^2+2d q+K_{\rm ax}-d=0.
    \label{app:uniqueness_quadratic_q}
\end{equation}
Differentiating twice and evaluating at an arbitrary stationary point $\eta_\gamma$ yields
\begin{equation}
    q''(\eta_\gamma)=-\frac{K_{\rm ax}''(\eta_\gamma)-\frac{d^2}{2}q(\eta_\gamma)^2}{2d\left[1+\frac{d}{4}(1-\eta_\gamma^2)q(\eta_\gamma)\right]}.
    \label{app:uniqueness_q_second_derivative}
\end{equation}
We now show that this expression is strictly negative at every stationary point inside the cavity. To this end, we introduce
\begin{equation}
    d_{\rm mid}\equiv K_{\rm ax}(\eta=0)=1+\frac{\alpha^2+\beta^2}{2}=d_{\rm ax}+\frac{(\alpha-\beta)^2}{2}> d_{\rm ax},
\end{equation}
where the inequality is strict because $\alpha\neq\beta$ in the cavity regime.\smallskip

The relevance of this quantity follows from the strict radial monotonicity of $K$ along the equatorial plane $\mu=0$, established in Eq.~(\ref{eq:equatorial_radial_derivative}). Any point on this plane satisfying $K<d$ is connected to spatial infinity along increasing $\lambda$, and hence cannot belong to the bounded cavity. Since the cavity contains the axial minimum $\eta_{\rm ax}$ and cannot intersect the equatorial plane, $\mu$ has the same sign as $\eta_{\rm ax}$ throughout the cavity. Recalling that $\beta^2-\alpha^2=2A$, we obtain
\begin{equation}
    A\mu<0.
    \label{eq:cavity_mu_sign}
\end{equation}

For $d>d_{\rm mid}$, the midpoint of the internal axis belongs to the axial non-ergoregion interval, contradicting boundedness. The limiting case $d=d_{\rm mid}$ is also excluded, since $\partial_\lambda K(1,0)<0$ ensures that axial points sufficiently close to the midpoint can be connected to the equatorial non-ergoregion without crossing the ergosurface. Consequently,
\begin{equation}
    d_{\rm ax}<d<d_{\rm mid}.
    \label{eq:cavity_dmid_bound}
\end{equation}

On the one hand, returning to Eq.~(\ref{app:uniqueness_quadratic_q}), and using $0<q<1$ inside the cavity together with $K_{\rm ax}\geq d_{\rm ax}$, we find
\begin{equation}
    0<2d q=d-K_{\rm ax}-\frac{d^2(1-\eta^2)}{4}q^2<d-K_{\rm ax}\leq d-d_{\rm ax}< d_{\rm mid}-d_{\rm ax}=\frac{(\alpha-\beta)^2}{2}.
\end{equation}
On the other hand, using Eq.~(\ref{eq:aligned_axis_derivatives}), for $|\eta|<1$, we get
\begin{equation}
    K_{\rm ax}''(\eta)>\frac{\alpha^2+\beta^2}{4}>\frac{(\alpha-\beta)^4}{16}>d^2 q^2,
\end{equation}
where we have used $\alpha^2+\beta^2<4$, guaranteed by regularity.\smallskip

Therefore, both the numerator and denominator in Eq.~(\ref{app:uniqueness_q_second_derivative}) are strictly positive, implying 
\begin{equation}
    q''(\eta_\gamma)<0,\qquad{\Omega_\psi^-}''(\eta_\gamma)=-\frac{q''(\eta_\gamma)}{(1-q(\eta_\gamma))^2}>0.
    \label{eq:axial_orbit_nondegeneracy}
\end{equation}
As established in Sec.~\ref{subsec:closed_photon_orbit}, $q$ is positive throughout $(\eta_-,\eta_+)$ and vanishes at its endpoints, so at least one interior maximum must exist. However, Eq.~(\ref{eq:axial_orbit_nondegeneracy}) shows that every stationary point is a nondegenerate maximum. Two distinct stationary points would therefore require an intervening stationary minimum, leading to a contradiction. Consequently, $\eta_\gamma$ is the unique stationary point of $q$, and $\Omega_\psi^-$ has a unique nondegenerate minimum there.

\subsection{Positive angular-velocity branch}

We now show that the positive angular-velocity branch admits no stationary points inside the cavity. Expressing Eq.~(\ref{eq:axial_angular_velocities}) in terms of $p(\eta)=2u(\eta)+q(\eta)$, we obtain
\begin{equation}
    \Omega_\psi^+=\frac{p}{1+p}.
\end{equation}
Thus, a stationary point of $\Omega_\psi^+$ would require $p'=0$. In terms of $p$, Eq.~(\ref{app:uniqueness_quadratic_q}) can be rewritten as
\begin{equation}
    \frac{d^2(1-\eta^2)}{4}p^2-2d p+K_{\rm ax}-d=0.
    \label{app:uniqueness_quadratic_p}
\end{equation}
Differentiating at a hypothetical stationary point $\eta_{p}$, where $p'(\eta_p)=0$, yields
\begin{equation}
    K_{\rm ax}'(\eta_p)=\frac{d^2 \eta_p}{2}p(\eta_p)^2.
    \label{app:uniqueness_stationary_hypo}
\end{equation}
Since $0<q<1$ inside the cavity, we have $p>2u$, implying
\begin{equation}
    \frac{d^2(1-\eta^2)^2}{4}p^2>16.
\end{equation}
Moreover, Eq.~(\ref{eq:cavity_mu_sign}) implies $A\eta<0$ on the internal axis within the cavity. Using Eq.~\eqref{app:uniqueness_stationary_hypo} together with the explicit expression for $K_{\rm ax}'$, we obtain
\begin{equation}
    16<\frac{d^2(1-\eta_p^2)^2}{4}p(\eta_p)^2=\frac{(1-\eta_p^2)^2}{2\eta_p}K_{\rm ax}'(\eta_p)=\alpha^2+\beta^2+\frac{A(1+\eta_p^2)}{\eta_p}<\alpha^2+\beta^2<4,
\end{equation}
which is a contradiction. Consequently, $\Omega_\psi^+$ has no stationary points inside the cavity, completing the proof of uniqueness within the axial $\psi$-fiber class.

\subsection{Instability along the symmetry axis}

Finally, we examine the stability of the unique axial $\psi$-fiber null orbit under perturbations along the internal symmetry axis. To this end, we consider the geodesic Hamiltonian $\mathscr H=\frac{1}{2} g^{\mu\nu} p_\mu p_\nu$, subject to the null constraint $\mathscr H=0$. The Killing vectors $\partial_t$ and $\partial_\psi$ imply the conservation of the energy $\varepsilon=-p_t$ and the angular momentum $L_\psi=p_\psi$, respectively, along the geodesic. Introducing the impact parameter $\ell=L_\psi/\varepsilon$, the Hamiltonian takes the form
\begin{equation}
    \mathscr H(\eta,p_\eta)=\frac{2p_\eta^2}{d^2\mathcal H_+(\eta)}+\frac{\varepsilon^2}{2}V_{\rm ax}(\eta)=0,
\label{app:instability_hamiltonian}
\end{equation}
where the effective potential is
\begin{equation}
    V_{\rm ax}(\eta)=-1+(\ell^2-1)u(\eta)-\frac{(1-\ell)^2}{2}\left(u(\eta)^2-2v(\eta)\right).
    \label{app:instability_potential}
\end{equation}
Using the angular velocities introduced in Eq.~(\ref{eq:axial_angular_velocities}), the potential can be factorized as
\begin{equation}
    V_{\rm ax}(\eta)=-\ell^2\mathcal{H}_-(\eta)\left(\frac{1}{\ell}-\Omega_{\psi}^- (\eta)\right)\left(\frac{1}{\ell}-\Omega_\psi^+ (\eta)\right).
    \label{app:instability_factorized}
\end{equation}
At the photon orbit $\eta=\eta_\gamma$, since the tangent vector is proportional to the Killing field, nullity implies $\varepsilon=\Omega_\gamma L_\psi$. Therefore,
\begin{equation}
    \frac{1}{\ell}=\Omega_\gamma=\Omega_\psi^-(\eta_\gamma),
\end{equation}
and the potential satisfies $V_{\rm ax}(\eta_\gamma)=V_{\rm ax}'(\eta_\gamma)=0$, where the vanishing of the derivative follows from $V_{\rm ax}'(\eta_\gamma)\propto{\Omega_\psi^-}'(\eta_\gamma)=0$. Differentiating Eq.~(\ref{app:instability_factorized}) twice, keeping $\ell$ fixed and using Eq.~(\ref{eq:axial_photon_q_function}), yields
\begin{equation}
    V_{\rm ax}''(\eta_\gamma)=-2\ell^2\sqrt{\mathcal{H}_+(\eta_\gamma)}{\Omega_\psi^-}''(\eta_\gamma)<0,
\end{equation}
where the inequality follows from the nondegeneracy of the minimum established in Eq.~(\ref{eq:axial_orbit_nondegeneracy}).\smallskip

To determine the stability of the orbit, we linearize Hamilton's equations around $(\eta,p_\eta)=(\eta_\gamma,0)$, keeping the conserved quantities $\varepsilon$ and $L_\psi$ fixed. Introducing the perturbations $\eta=\eta_\gamma+\delta\eta$ and $p_\eta=\delta p_\eta$, we obtain, up to first order,
\begin{equation}
    \delta\dot{\eta}=\frac{4}{d^2\mathcal{H}_+(\eta_\gamma)}\delta p_\eta, \qquad \delta\dot{p}_\eta=-\frac{\varepsilon^2}{2}V_{\rm ax}''(\eta_\gamma)\delta\eta,
\end{equation}
where dots denote derivatives with respect to an affine parameter. Combining these equations yields
\begin{equation}
    \delta\Ddot{\eta}=-\frac{2\varepsilon^2V_{\rm ax}''(\eta_\gamma)}{d^2 \mathcal{H}_+(\eta_\gamma)} \delta\eta.
\end{equation}
Since the coefficient on the right-hand side is strictly positive, the linearized equation admits an exponentially growing mode. Moreover, since $V_{\rm ax}$ has a strict local maximum equal to zero at $\eta_\gamma$, nearby displaced trajectories can satisfy the null constraint with real momenta. Therefore, the unique axial $\psi$-fiber null orbit is unstable under null perturbations along the symmetry axis.
\newpage
\section{Auxiliary inequalities for pure angular null geodesics}
\label{app:killing_orbits}

Here we establish the inequalities required to exclude pure angular off-axis null Killing geodesics in Sec.~\ref{subsec:null_killing_geodesics}. Throughout this appendix, we assume the cavity conditions $\delta^2>1$ and $d_{\rm ax}<d<d_{\rm off}$.\smallskip

Reversing the orientation of the symmetry axis and exchanging the two centers induces the transformation $(z,\phi,j_1,j_2)\mapsto(-z,-\phi,-j_2,-j_1)$, under which the metric retains its form. This maps $A\to-A$ while leaving $B$ unchanged. Since $A=0$ implies $\delta=0$, we may assume $A>0$ without loss of generality. This implies $\beta>\alpha$ and selects the $\delta>1$ branch, which requires $\alpha<1$ and hence $j_1>0$. Together with regularity and the fact that the cavity lies in $\mu<0$, by Eq.~(\ref{eq:cavity_mu_sign}), we obtain the following restrictions throughout the off-axis cavity:
\begin{equation}
        \lambda>1,\qquad -1<\mu<0,\qquad A>0,\qquad A+|B|<1,\qquad 0<A-B=2j_1<1,
    \label{app:eq_A_conditions}
\end{equation}

\subsection{Radial behaviour of $K$}
\label{app:pure_radial}

Differentiating $K$ with respect to $\lambda$, we obtain
\begin{equation}
    \partial_\lambda K=\frac{N(\lambda,\mu)}{\lambda^2(\lambda^2-\mu^2)^3},
    \label{app:eq_partial_lambda_K}
\end{equation}
where
\begin{align}
    N(\lambda,\mu)={}&(A\mu-2)\lambda^6+2B(3\mu^2-1)\lambda^5+3A\mu(4\mu^2-3)\lambda^4+2B\mu^2(5\mu^2-7)\lambda^3+\nonumber\\[2mm]
    &\mu^2\left[2\mu^2+A\mu(3\mu^2-8)\right]\lambda^2+A\mu^5.
\end{align}

The denominator in Eq.~(\ref{app:eq_partial_lambda_K}) is strictly positive, so establishing $\partial_\lambda K>0$ within the cavity amounts to proving $N>0$. Following the boundedness argument used to establish Eq.~(\ref{eq:cavity_mu_sign}), it suffices to show that $N$ is strictly decreasing with $\lambda$. Indeed, if $N\leq0$ at a point within the cavity, $K$ would decrease as $\lambda$ increases at fixed $\mu$, connecting that point to spatial infinity without leaving $K<d$, in contradiction with boundedness. Thus, we only need to establish $\partial_\lambda N<0$.\smallskip

To prove this inequality, we exploit the affine dependence of $\partial_\lambda N$ on $A$ and $B$. At fixed $\lambda$ and $\mu$, the restrictions $A>0$ and $A+|B|<1$ place every admissible pair
$(A,B)$ inside the triangle with vertices $(1,0)$, $(0,1)$, and $(0,-1)$. We can therefore write
\begin{equation}
    \partial_\lambda N=-2\lambda\left(A N_0+\frac{1-A+B}{2}N_++\frac{1-A-B}{2}N_-\right),
    \label{app:eq_pure_N_vertices}
\end{equation}
where
\begin{align}
    N_0\,={}&3(2-\mu)\lambda^4-6\mu(4\mu^2-3)\lambda^2-\mu^3(3\mu^2+2\mu-8),\\[2mm]
    N_\pm={}&6\lambda^4\pm5(1-3\mu^2)\lambda^3\pm3(7\mu^2-5\mu^4)\lambda-2\mu^4.
\end{align}
The three coefficients inside the bracket in Eq.~\eqref{app:eq_pure_N_vertices} are strictly positive and sum to unity. Therefore, it is sufficient to establish $N_0,N_\pm>0$. To this end, direct differentiation and rearrangement give
\begin{align}
    \partial_\lambda N_0\,&=12\lambda\left[(2-\mu)(\lambda^2-1)+2(1-\mu)(2\mu^2+2\mu+1)\right]>0,\\[2mm]
    \partial_\lambda N_-&=\lambda^2(24\lambda-15)+\mu^2(45\lambda^2-21)+15\mu^4>0,\\[2mm]
    \partial_\lambda N_+&=(1-\mu^2)\left[\lambda^2(24\lambda+15)+15\mu^2\right]+6\mu^2(\lambda-1)(4\lambda^2-\lambda-1)>0.
\end{align}
Consequently, all three polynomials are strictly increasing with $\lambda$, so it suffices to establish their positivity at their limiting values as $\lambda\to1^+$. At this point, they can be rearranged as
\begin{align}
    N_0\,(1,\mu)&=(1-\mu)\left[\mu^2\left(3\mu^2+5\mu+\frac94\right)+\frac34(25\mu^2+28\mu+8)\right]>0,\\[2mm]
    N_-(1,\mu)&=13\left(\mu^2-\frac{3}{13}\right)^2+\frac{4}{13}>0,\\[2mm]
    N_+(1,\mu)&=(1-\mu^2)(11+17\mu^2)>0,
\end{align}
where both quadratic factors in $N_0$ have negative discriminants. Therefore, $\partial_\lambda N<0$. By the boundedness argument given above, we conclude that $\partial_\lambda K>0$ throughout the off-axis cavity.

\subsection{Azimuthal inequalities}
\label{app:pure_phi}

We now establish the inequalities required for the exclusion of pure $\phi$-motion in Sec.~\ref{subsec:null_killing_geodesics}. For the functions $G$ and $H$ defined in Eq.~(\ref{eq:phi_auxiliary_functions}), we show that
\begin{equation}
    G>0,\qquad\partial_\lambda G>0,\qquad\partial_\lambda\left(\frac{H}{G}\right)>0,
    \label{app:eq_pure_angular_signs}
\end{equation}
throughout the off-axis cavity, taking $A>0$ as established above.\smallskip

From the metric in Eq.~(\ref{eq:aligned_metric_dimless}), the relevant components are
\begin{align}
    g_{t\phi}&=\frac{1}{\mathcal H_+}\left[-u\,\omega_\phi^0+\frac{u^2-2v}{2}(\omega_\phi^0-\omega_\phi^1)\right],\\[2mm]
    g_{\phi\phi}&=\mathcal H_+\rho^2+\frac{1}{\mathcal H_+}\left[(\omega_\phi^0)^2-2(1+u)\,\omega_\phi^0\,(\omega_\phi^0-\omega_\phi^1)+\mathcal H_-(\omega_\phi^0-\omega_\phi^1)^2\right].
    \label{app:eq_azimuthal_metric}
\end{align}

\paragraph{Positivity of $G$.}
Substituting $g_{t\phi}$ into Eq.~(\ref{eq:phi_auxiliary_functions}) and using the definitions of $U$, $V$, and $K$, we obtain
\begin{equation}
    G=d\,\omega_\phi^0-K(\omega_\phi^0-\omega_\phi^1).
    \label{app:eq_G_expression}
\end{equation}
Expressing this result in prolate coordinates and using the parameter restrictions in Eq.~\eqref{app:eq_A_conditions}, we obtain
\begin{equation}
    G=\frac{2(\lambda^2-1)}{\lambda(\lambda^2-\mu^2)^2}\left[A(\lambda+\mu)^2-2\lambda\mu(\lambda+A-B)\right]>0,
\end{equation}

\paragraph{Positivity of $\partial_\lambda G$.} 
Differentiating Eq.~(\ref{app:eq_G_expression}) and isolating the contribution proportional to $\partial_\lambda K$, we can rearrange the remaining terms using the explicit metric functions to obtain
\begin{equation}
    \partial_\lambda G=-\frac{2}{\mu}\left[\partial_\lambda K+(1-\mu^2)\left(\frac{\lambda-2j_1}{(\lambda+\mu)^3}+\frac{\lambda+2j_2}{(\lambda-\mu)^3}\right)\right]>0.
\end{equation}

\paragraph{Positivity of $\partial_\lambda(H/G)$.}
Unlike the preceding inequalities, we have not been able to identify a comparably concise analytical proof. We therefore exploit the polynomial structure of the numerator. Substituting the explicit metric expressions for $G$ and $H$ and expressing the result in prolate coordinates, we obtain
\begin{equation}
    \partial_\lambda\left(\frac{H}{G}\right)=\frac{P(\lambda,\mu,A,B,d)}{(\lambda^2-\mu^2)^2\left[A(\lambda+\mu)^2-2\lambda\mu(\lambda+A-B)\right]^2},
\end{equation}
where $P$ has integer coefficients and contains 118 nonvanishing monomials.\smallskip

Since the denominator is strictly positive, it suffices to establish $P>0$. To this end, we enlarge the parameter restrictions established above. In particular, the off-axis cavity is contained within the larger domain
\begin{equation}
    \lambda>1,\qquad d>1,\qquad -1<\mu<0,\qquad 0<A<1,\qquad 0<A-B<1,
\end{equation}
where the regularity condition $A+|B|<1$ has been relaxed. The advantage of this domain is that the bounded quantities $-\mu$, $A$, and $A-B$ independently belong to $(0,1)$, while $\lambda-1$ and $d-1$ are strictly positive. This motivates expanding $P$ in a product basis adapted to these restrictions, using Bernstein polynomials for the bounded quantities,
\begin{equation}
    \mathcal B_{k,n}(t)=\binom{n}{k}t^k(1-t)^{n-k},\qquad k=0,\ldots,n,
\end{equation}
which are strictly positive for $0<t<1$, and ordinary powers of $\lambda-1$ and $d-1$ for the remaining variables. With this choice of basis, we express $P$ as
\begin{align}
    P={}&
    \sum_{i_1=0}^{9}\sum_{i_2=0}^{2}
    \sum_{i_3=0}^{9}\sum_{i_4=0}^{3}\sum_{i_5=0}^{3}
    c_{i_1,i_2,i_3,i_4,i_5}(\lambda-1)^{i_1}(d-1)^{i_2}\mathcal B_{i_3,9}(-\mu)\,
    \mathcal B_{i_4,3}(A)\,
    \mathcal B_{i_5,3}(A-B),
\end{align}
where the summation limits and the degrees of the Bernstein polynomials are determined by the polynomial degrees of $P$ in the respective variables.\smallskip

By exact symbolic computation, we find that all $4499$ nonvanishing coefficients $c_{i_1,i_2,i_3,i_4,i_5}$ are strictly positive, meaning that $P>0$, and hence
\begin{equation}
    \partial_\lambda\left(\frac{H}{G}\right)>0.
\end{equation}
The explicit polynomial and the verification of these coefficients are provided in an ancillary \textsc{Mathematica} notebook~\cite{MierAlonso:2026supplementary}.
\newpage
\section{Mixed angular null Killing geodesics}
\label{app:mixed_angular_motion}

Here we derive the transverse equation, discriminant, and Jacobian used in Sec.~\ref{subsubsec:mixed_angular_motion}. Throughout this appendix, we assume the cavity conditions $\delta^2>1$ and $d_{\rm ax}<d<d_{\rm off}$. We work in the dimensionless coordinates $(\xi,\zeta)$ and introduce $\chi=\xi^2$. The subscript $\gamma$ denotes evaluation at $(\chi,\zeta,\Omega_\psi)=(0,\zeta_\gamma,\Omega_\gamma)$, leaving $\Omega_\phi$ free. All spatial derivatives are taken at fixed angular velocities.

\subsection{Transverse equation}

To derive the transverse equation in Eq.~(\ref{eq:mixed_transverse}), we first express the squared norm of the general Killing field in terms of the metric functions. Using Eq.~(\ref{eq:aligned_metric_dimless}), we obtain
\begin{align}
    k^2={}&-\left[1-\Omega_\psi+(\omega_\phi^0-\omega_\phi^1)\Omega_\phi\right]^2+\frac{1}{\mathcal H_+}\left[u(1-\Omega_\psi)-\Omega_\psi+\left(u\,\omega_\phi^0-(1+u)\omega_\phi^1\right)\Omega_\phi\right]^2+\nonumber\\[2mm]
    &+d^2\mathcal H_+\chi\,\Omega_\phi^2.
    \label{app:eq_mixed_norm}
\end{align}
Near the axial orbit, the distances $r_i=d\sqrt{(\zeta-\zeta_i)^2+\chi}$ remain nonzero, so the metric functions and $k^2$ are analytic in $(\chi,\zeta)$ around $\chi=0$. For $\xi>0$, the transverse geodesic condition is equivalent to $\partial_\chi k^2=0$, since $\partial_\xi k^2=2\xi\,\partial_\chi k^2$. At the symmetry axis, however, $\partial_\xi k^2$ vanishes automatically, whereas $\partial_\chi k^2$ generally does not. Thus, evaluating the latter at $\chi=0$ provides a nontrivial limiting condition for possible off-axis continuations.\smallskip

On the internal axis, $\omega_\phi^0=\omega_\phi^1=0$. Differentiating the metric functions and using the harmonicity of $u$ and $v$, we obtain, at $\chi=0$,
\begin{align}
    \partial_\chi(\omega_\phi^0-\omega_\phi^1)
    &=\frac{d}{2}\partial_\zeta u,
    &\partial_\chi\omega_\phi^0
    &=-\frac{d}{2}\partial_\zeta v,\nonumber\\[2mm]
    \partial_\zeta^2u&=-4\partial_\chi u,
    &\partial_\zeta^2v&=-4\partial_\chi v.
    \label{app:eq_mixed_axis_identities}
\end{align}
Furthermore, imposing axial nullity and stationarity, $k^2=0$ and $\partial_\zeta k^2=0$, respectively, on the negative angular-velocity branch yields
\begin{align}
    u_\gamma(1-\Omega_\gamma)-\Omega_\gamma
    &=\left.(1-\Omega_\gamma)\sqrt{\mathcal H_+}\right|_\gamma,\nonumber\\[2mm]
    \left.\partial_\zeta\mathcal H_+\right|_\gamma
    &=\left.2\sqrt{\mathcal H_+}\,\partial_\zeta u\right|_\gamma.
    \label{app:eq_mixed_axis_conditions}
\end{align}

Differentiating Eq.~(\ref{app:eq_mixed_norm}) and using Eqs.~(\ref{app:eq_mixed_axis_identities}--\ref{app:eq_mixed_axis_conditions}), we recover the quadratic equation~(\ref{eq:mixed_transverse}). Its constant term $C_\gamma$ is given by
\begin{equation}
    C_\gamma=\left.\frac{(1-\Omega_\gamma)^2}{\mathcal H_+}\left(2\sqrt{\mathcal H_+}\,\partial_\chi u-\partial_\chi\mathcal H_+\right)\right|_\gamma.
    \label{app:eq_mixed_C_explicit}
\end{equation}
To establish its sign, we use axial stationarity, $\left.\partial_\mu F_\psi\right|_\gamma=0$, together with $\left.\partial_\chi\lambda\right|_\gamma=\left.U/2\right|_\gamma$. The chain rule and the rescaling in Eq.~(\ref{eq:rescaled_killing_norm}), evaluated on the null orbit, give
\begin{equation}
    C_\gamma=\left.\frac{U}{2}\partial_\lambda k^2\right|_{\gamma,\Omega_\phi=0}=\left.\frac{U}{2(d+U-K)}\partial_\lambda F_\psi\right|_\gamma>0.
    \label{app:eq_mixed_C_radial}
\end{equation}
Indeed, Eq.~(\ref{eq:rescaled_psi_derivative}) remains strictly positive at the axial orbit, since $\partial_\lambda K\geq0$ by continuity from the off-axis cavity, $\partial_\lambda U<0$, and $\Omega_\gamma\neq0$.

\subsection{Discriminant and Jacobian}

We next establish the discriminant identity in Eq.~(\ref{eq:mixed_discriminant}). Differentiating Eq.~(\ref{app:eq_mixed_norm}) twice with respect to $\zeta$ and using the axial conditions in Eq.~(\ref{app:eq_mixed_axis_conditions}), we obtain
\begin{align}
    \left.\partial_\zeta^2 k^2\right|_\gamma&=\left.\frac{(1-\Omega_\gamma)^2}{\mathcal H_+}\left[2(\partial_\zeta u)^2+2\sqrt{\mathcal H_+}\,\partial_\zeta^2u-\partial_\zeta^2\mathcal H_+\right]\right|_\gamma=\left.\frac{(1-\Omega_\gamma)^2}{\mathcal H_+}(\partial_\zeta u)^2\right|_\gamma-4C_\gamma.
\end{align}
The second equality follows from Eqs.~(\ref{app:eq_mixed_axis_identities}--\ref{app:eq_mixed_C_explicit}), together with $\partial_\zeta^2\mathcal H_+=(\partial_\zeta u)^2-4\partial_\chi\mathcal H_+$ on the internal axis. Multiplying by $d^2\left.\mathcal H_+\right|_\gamma$ and recalling $U=du$, we recover the discriminant identity in Eq.~(\ref{eq:mixed_discriminant}).\smallskip

To establish its positivity, we differentiate the axial nullity condition $S(\eta,\Omega_\psi^-(\eta))=0$ twice with respect to $\eta$. Evaluating at $\eta=\eta_\gamma$ and using Eqs.~(\ref{eq:axial_photon_angular_derivative}--\ref{eq:axial_photon_stationary_condition}), together with $\eta=2\zeta$, we obtain
\begin{equation}
    \left.\partial_\zeta^2 k^2\right|_\gamma
    =\left.\frac{8}{\sqrt{\mathcal H_+}}\right|_\gamma
    {\Omega_\psi^-}''(\eta_\gamma)>0,
    \label{eq:mixed_axial_curvature}
\end{equation}
where the inequality follows from Eq.~(\ref{eq:axial_orbit_nondegeneracy}). Hence, the discriminant in Eq.~(\ref{eq:mixed_discriminant}) is strictly positive, and the transverse quadratic in Eq.~(\ref{eq:mixed_transverse}) admits two distinct real roots,
\begin{equation}
    \Omega_{\phi,\gamma}^{\pm}
    =\frac{-d(1-\Omega_\gamma)\left.\partial_\zeta u\right|_\gamma
    \pm\sqrt{\Delta_\gamma}}
    {2d^2\left.\mathcal H_+\right|_\gamma},
    \label{app:eq_mixed_roots}
\end{equation}
which are both nonzero since $C_\gamma>0$.\smallskip

Finally, we evaluate the Jacobian required for the analytic continuation. On the internal axis, $k^2$ and $\partial_\zeta k^2$ are independent of $\Omega_\phi$, while $\partial_\zeta k^2=0$ at the axial orbit. Hence, the Jacobian matrix at either root takes the form
\begin{equation}
    \left.
    \frac{\partial(k^2,\partial_\zeta k^2,\partial_\chi k^2)}
    {\partial(\zeta,\Omega_\psi,\Omega_\phi)}
    \right|_{\gamma,\pm}
    =
    \begin{pmatrix}
        0 & \left.\partial_{\Omega_\psi}k^2\right|_\gamma & 0\\
        \left.\partial_\zeta^2k^2\right|_\gamma & * & 0\\
        * & * & \left.\partial_{\Omega_\phi}\partial_\chi k^2\right|_{\gamma,\pm}
    \end{pmatrix},
\end{equation}
where the omitted entries do not contribute to the determinant. Differentiating Eq.~(\ref{eq:mixed_transverse}) with respect to $\Omega_\phi$ and evaluating at the roots gives
\begin{equation}
    \left.\partial_{\Omega_\phi}\partial_\chi k^2\right|_{\gamma,\pm}=\pm\sqrt{\Delta_\gamma}.
\end{equation}
Therefore,
\begin{align}
    J_\pm&=-\left.\partial_{\Omega_\psi}k^2\right|_\gamma\left.\partial_\zeta^2k^2\right|_\gamma\left.\partial_{\Omega_\phi}\partial_\chi k^2\right|_{\gamma,\pm}=\pm2d\left(\left.\partial_\zeta^2k^2\right|_\gamma\right)^{3/2}
    \neq0,
\end{align}
reproducing Eq.~\eqref{eq:mixed_jacobian}.
\newpage
\section{Kaluza--Klein reduction along the
\texorpdfstring{$\psi$}{psi}-fiber}
\label{app:kk_reduction}

Here we describe the four-dimensional interpretation of the axial null geodesic constructed in Sec.~\ref{subsec:closed_photon_orbit}. By reducing the geometry along the compact $\psi$-fiber, we show that this orbit corresponds to a charged particle in static equilibrium, whose instability along the symmetry axis is reflected in a local maximum of its static energy at fixed charge.

\subsection{Reduced geometry}

Using $\rho=d\xi$ and $z=d\zeta$, the line element in Eq.~(\ref{eq:aligned_metric_dimless}) takes the standard Kaluza--Klein form~\cite{Overduin:1997sri}
\begin{equation}
    ds^2=\hat g_{\mu\nu}\,dx^\mu dx^\nu
    +N^2\left(d\psi+\mathcal A_\mu dx^\mu\right)^2,
    \qquad x^\mu=(t,\xi,\phi,\zeta),
    \label{eq:kk_form}
\end{equation}
where the scalar $N>0$, the gauge field $\mathcal A=\mathcal A_t\,dt+\mathcal A_\phi\,d\phi$, and the four-dimensional quotient metric are given by
\begin{align}
    N^2&=\frac{\mathcal H_-}{\mathcal H_+},\qquad
    \mathcal A_t=-\frac{u^2-2v}{2\mathcal H_-},\qquad
    \mathcal A_\phi=\omega_\phi^1+\mathcal A_t\omega_\phi^0,
    \label{eq:kk_gauge}\\[2mm]
    d\hat s^2&=-\frac{(dt+\omega_\phi^0\,d\phi)^2}{\mathcal H_-}
    +d^2\mathcal H_+
    \left(d\xi^2+d\zeta^2+\xi^2d\phi^2\right).
    \label{eq:kk_metric4}
\end{align}
Since $\hat g_{tt}=-1/\mathcal H_-<0$ throughout the regular exterior, the reduced geometry has no ergoregion. The five-dimensional ergoregion instead arises from the fiber contribution to $g_{tt}=\hat g_{tt}+N^2\mathcal A_t^2$, which reproduces Eq.~(\ref{eq:aligned_gtt}).\smallskip

The gauge field also provides a complementary interpretation of the spatial ergosurface topologies discussed in Sec.~\ref{sec:global_topology}. Using Eq.~(\ref{eq:aligned_omega_dimless}) and noting that $\omega_\phi^0$ vanishes on the symmetry axis, the magnetic flux of $\mathcal F=d\mathcal A$ through a small sphere $S_i^2$ enclosing the $i$-th center is
\begin{equation}
    \int_{S_i^2}\mathcal F=4\pi.
\end{equation}
For the periodicity $\psi\sim\psi+4\pi$, each center carries a unit Kaluza--Klein magnetic charge, while the total flux $8\pi$ at infinity is consistent with the lens-space topology $L(2,1)$.\smallskip

\subsection{Charged-particle interpretation}

Following the notation of Appendix~\ref{app:uniqueness_instability_exclusion_orbit}, we denote the conserved energy and fiber momentum by $\varepsilon=-p_t$ and $L_\psi=p_\psi$, respectively. The inverse metric associated with Eq.~(\ref{eq:kk_form}) yields
\begin{equation}
    g^{MN}p_Mp_N=\hat g^{\mu\nu}\left(p_\mu-L_\psi\mathcal A_\mu\right)\left(p_\nu-L_\psi\mathcal A_\nu\right)+\frac{L_\psi^2}{N^2}.
    \label{eq:kk_hamiltonian}
\end{equation}
For $L_\psi\neq0$, the five-dimensional null condition is therefore the mass-shell condition of a four-dimensional particle with charge $L_\psi$ and position-dependent mass $m=|L_\psi|/N$ in the metric $\hat g$~\cite{PoncedeLeon:2002xr,Baptista:2024uyc}. The dependence of the mass on $N$ describes its coupling to the scalar field. In the Einstein frame, $g^{\rm E}_{\mu\nu}=N\hat g_{\mu\nu}$, the corresponding mass is $|L_\psi|N^{-3/2}$.\smallskip

On the internal axis, $\omega_\phi^0=\mathcal A_\phi=0$. Consider such a particle instantaneously at rest there, with vanishing reduced spatial momenta. Imposing the null constraint in Eq.~(\ref{eq:kk_hamiltonian}) together with the future-directed condition $\varepsilon+L_\psi\mathcal A_t>0$ yields the static energy
\begin{equation}
    \varepsilon_{\rm stat}(\eta)=-L_\psi\mathcal A_t+\frac{|L_\psi|}{N}\sqrt{-\hat g_{tt}},
    \label{eq:kk_static_energy}
\end{equation}
where the reduced fields are evaluated at $\xi=0$ and $\zeta=\eta/2$. The two terms represent the electrostatic contribution and the redshifted rest energy, respectively. Using Eqs.~(\ref{eq:kk_gauge}), (\ref{eq:kk_metric4}) and~(\ref{eq:axial_angular_velocities}), together with the identity $\mathcal H_-=(1+u)^2-\mathcal H_+$, we obtain
\begin{equation}
    \varepsilon_{\rm stat}(\eta)
    =
    \begin{cases}
        L_\psi\Omega_\psi^+(\eta), & L_\psi>0,\\[1mm]
        L_\psi\Omega_\psi^-(\eta), & L_\psi<0.
    \end{cases}
    \label{eq:kk_energy_branches}
\end{equation}
These two branches recover the roots of the axial null constraint obtained from the factorization in Eq.~(\ref{app:instability_factorized}).\smallskip

The particle remains at rest if, in addition, $\dot p_\eta=-\partial_\eta(g^{MN}p_Mp_N)/2=0$ at fixed $\varepsilon$ and $L_\psi$. Since $\partial_\varepsilon(g^{MN}p_Mp_N)=-2|L_\psi|\sqrt{\mathcal H_+}\neq0$ at rest, differentiating the null constraint along $\varepsilon=\varepsilon_{\rm stat}$ at fixed $L_\psi$ and using Eq.~(\ref{eq:kk_energy_branches}) shows that this condition is equivalent to
\begin{equation}
    \partial_\eta\varepsilon_{\rm stat}=0\quad\Longleftrightarrow\quad\frac{d\Omega_\psi^\pm}{d\eta}=0,
    \label{eq:kk_equilibrium}
\end{equation}
which reproduces the geodesic condition in Eq.~(\ref{eq:axial_photon_stationary_condition}). In the reduced description, this is the condition of force balance.\smallskip

The spatially closed null geodesic at $\eta=\eta_\gamma$ belongs to the negative branch of Eq.~(\ref{eq:kk_energy_branches}). Its static energy therefore satisfies $\varepsilon_{\rm stat}=-|L_\psi|\Omega_\psi^-$. It follows from Eq.~(\ref{eq:axial_orbit_nondegeneracy}) that, at fixed $L_\psi$, $\varepsilon_{\rm stat}$ has a nondegenerate maximum at $\eta_\gamma$, in agreement with the instability established in Appendix~\ref{app:uniqueness_instability_exclusion_orbit}.

\end{document}